\documentclass[journal]{IEEEtran}
\usepackage{amsmath,amssymb,amsthm}
\usepackage{cite}
\usepackage{booktabs}
\usepackage{graphicx}
\usepackage{tikz}
\usetikzlibrary{arrows.meta,positioning,calc}

\newtheorem{theorem}{Theorem}
\newtheorem{proposition}{Proposition}
\newtheorem{lemma}{Lemma}
\newtheorem{corollary}{Corollary}
\newtheorem{remark}{Remark}
\newtheorem{assumption}{Assumption}

\newcommand{\sgn}{\mathrm{sgn}}
\newcommand{\sdc}{s_{DC}}
\newcommand{\xdc}{x_{DC}}
\newcommand{\udc}{U_{DC}}
\newcommand{\wc}{\omega_c}
\newcommand{\tdu}{\tau_d^{\uparrow}}
\newcommand{\tdd}{\tau_d^{\downarrow}}

\begin{document}

\title{Frequency Content of the Sliding Variable in Relay Sliding Mode Control With First-Order Actuator Dynamics}

\author{Devesh~Upadhyay$^{1,\ddagger}$,~\IEEEmembership{Senior~Member,~IEEE}, and Bradley~C.~Glenn$^{2}$\\[4pt]
{\normalsize $^{1}$[Institution], Canton, MI, USA, \quad $^{2}$Huntington National Bank, Columbus, OH, USA}\\
{\normalsize $^{\ddagger}$Corresponding author, e-mail: deveshu@gmail.com}%
\thanks{Extended version of a manuscript submitted to the IEEE Transactions on Automatic Control.}}

\markboth{Preprint}%
{Upadhyay and Glenn: Frequency Content of the Sliding Variable With Actuator Dynamics}

\maketitle

\begin{abstract}
Chattering limits the practical use of relay sliding mode control. Control design requires sizing actuators, placing filters, choosing the sample time and budgeting steady-state accuracy. For a sliding mode controller, each of these decisions depends on three quantities: the chatter frequency, the ripple at each point of the loop, and the mean tracking error. The same quantities are also needed to choose and size a remedy for chattering. We derive them for a relay loop that drives a first-order plant through a first-order actuator under a nonzero constant reference, and group the results by how far they can be relied on. \emph{Exact:} a nonsmooth Lyapunov argument shows that the continuous-time loop has no nonconstant periodic solution; for the loop sampled with a zero-order hold, we give a closed-form orbit test for any switching pattern, a decision-delay test for single-pulse patterns, the mean state in terms of the duty cycle, and, for single-pulse patterns, the line spectrum at each point of the loop. \emph{Model:} replacing the sampler by a constant decision delay gives switching conditions, solved without a describing function, that capture how the period and duty cycle change together with the reference. \emph{Approximate:} a two-input describing-function harmonic balance and its small-bias linearization give closed-form estimates. \emph{Numerical:} experiments computed without numerical integration measure the error of the model and the estimates, and show ten coexisting symmetric orbits at zero reference, single-pulse orbits over only a fifth of the reference range, and long multi-pulse patterns that dither the duty cycle elsewhere.
\end{abstract}


\IEEEpeerreviewmaketitle

\section{Introduction}
\label{sec:intro}

\subsection{Motivation}

\IEEEPARstart{R}{elay} sliding mode control is attractive because the design is simple and the closed loop is insensitive to matched disturbances and parameter error \cite{utkin1977,utkin1992,edwards1998,shtessel2014}. Its main practical obstacle is chattering: a sustained oscillation of the control and of the sliding variable \cite{young1999,lee2007,levant2010chat}. It is usually attributed to dynamics left out of the design model, such as actuators and sensors \cite{fridman2001,fridman2002,boiko2005tac,levant2010act}, or to the finite switching rate of a digital implementation \cite{furuta1990,gao1995}.

For the designer, chattering raises concrete questions. At what frequency will the loop oscillate? How large is the ripple at the actuator, and how large at the controlled output? Which harmonics come with it? How far does the mean of the output sit from the setpoint? The answers decide whether the actuator is worked within its rating, whether a spectral line excites a lightly damped mode of the actuator, the plant or its mounting structure, whether it falls inside the bandwidth of a sensor or an outer loop, where it is measured or acted on instead of being filtered out, and how much of the accuracy promised by the ideal sliding mode survives implementation. They are also needed before a remedy can be chosen and sized, whether that is a boundary layer, an observer, a higher-order algorithm or a faster sample rate \cite{young1999,lee2007,bartolini1998}: each of these trades ripple against accuracy or cost, and the trade cannot be made without knowing the ripple and the accuracy of the plain relay loop first.

A first-order plant behind a first-order actuator is the minimal two-lag model of such a loop, and it is small enough to be worked in closed form. A nonzero constant setpoint is the normal operating condition, and it generally makes the switching asymmetric, which changes both the spectrum and the mean. This paper works that case in full.

\subsection{What the Analysis Offers for Design}

Each result below is tied to a design decision.
\begin{itemize}
\item \emph{Where the ripple is, and how big.} For a pattern with one pulse per period, Table~\ref{tab:freq} gives every line at five points of the loop. All points carry the same frequencies, but the envelope falls as $1/n$ at the relay output, $1/n^2$ at the actuator output and $1/n^3$ at the plant output. The actuator therefore sees harmonics that a measurement of the output hides. This sets where a filter or a notch is useful and what the actuator must be rated for.
\item \emph{Mean accuracy from a quantity that is easy to measure.} By Proposition~\ref{prop:xdc} and Corollary~\ref{cor:D}, the mean state and mean error follow exactly from the relay duty cycle, which can be counted from the switching signal with no filtering of $x$.
\item \emph{Sample time as a design variable.} The sample time sets which chatter frequencies are possible. Propositions~\ref{prop:orbits} and~\ref{prop:delays} test exactly which switching patterns are orbits. Several orbits can coexist, so a specification must clear a band and not one predicted line.
\item \emph{Dependence on the operating point.} The constant-delay model of Section~\ref{sec:cdm} gives the trend of the pulse rate and of the mean error with the reference, including the fall of the pulse rate at large bias.
\item \emph{Relay gain.} Scaling the relay gain and the reference together scales every signal and preserves the set of possible switching patterns (Remark~\ref{rem:scaling}). The gain therefore trades the range of references the relay can hold, $|x_{ref}|<KM$, against ripple.
\item \emph{Attribution.} By Theorem~\ref{thm:nonexistence} the actuator lag alone does not sustain chattering in this model. Steady chatter in an implementation then points to sampling or to another effect outside the model, and the remedy should be aimed there.
\item \emph{Diagnosis.} For a single-pulse pattern, even harmonics in a measured spectrum indicate a biased duty cycle. Lines below the mean pulse rate indicate a multi-pulse pattern.
\end{itemize}

\subsection{Relation to Prior Work}

Frequency-domain tools for predicting relay oscillations are well developed: the describing function and its two-input extension for a relay with a biased input \cite{gelb1968,atherton1975,khalil2002}, Tsypkin's exact method \cite{tsypkin1984}, and the locus of a perturbed relay system (LPRS) \cite{boiko2005lprs,boiko2009}. They have been applied to chattering in sliding mode loops with parasitic dynamics \cite{boiko2005tac,boiko2007}. Relay feedback around a linear part of pole excess two is known to produce many fast switches \cite{johansson1999,johansson2002}, and relay feedback with a time delay sustains the limit cycle used in relay autotuning \cite{astrom1984}. Bazanella and Parraga \cite{bazanella2016,bazanella2018} study sampled-data relay feedback and report that several limit cycles with quite different frequencies can coexist, the one reached depending on the initial state, so that continuous-time predictions can be far from the behaviour of the sampled loop. Tong \emph{et al.} \cite{tong2025} give existence conditions and period bounds for unimodal oscillations of discrete-time relay feedback under a monotonicity assumption on the impulse response.

The individual tools are established. The periodic solution of a linear system driven by a periodic switching sequence, on which Proposition~\ref{prop:orbits} rests, is the starting point of the sampled-data and discrete-time relay analyses in \cite{bazanella2016,tong2025}. The switching conditions of Section~\ref{sec:cdm} are the time-domain conditions of Tsypkin's method and of the LPRS \cite{tsypkin1984,boiko2009}, written for an asymmetric pulse. Propagating the Fourier series of the relay output through the linear blocks, as in Table~\ref{tab:freq}, is classical \cite{gelb1968,atherton1975}, and the mean offset of Corollary~\ref{cor:offset} is the two-input describing-function result \cite{gelb1968,boiko2009}, restated in this loop's parameters. The contribution of this paper is not a new tool but the combination of these tools for a biased, sampled sliding mode loop with actuator dynamics, together with a check of where each is exact. Specifically, it provides the treatment of biased and multi-pulse patterns, the decision-delay test that links the sampled loop to the delay model, the spectrum at each point of the loop, the separation of exact results from approximate ones, and a quantitative test of the approximations against the exact sampled loop.

\subsection{Four Kinds of Result}

The questions raised above do not all have exact answers, and a designer needs to know which answers can be relied on as stated and which carry an error. The results of this paper are therefore grouped into four kinds, each of which fills a gap left by the one before. The \emph{exact} results hold without approximation: they settle what cannot happen in continuous time, which switching patterns the sampled loop can sustain, and, once a pattern is known, its mean values and, for a single-pulse pattern, its full spectrum at every point of the loop (Sections~\ref{sec:ct}--\ref{sec:freqmap}). They do not say which pattern the loop will settle on, or how that pattern changes with the operating point. A \emph{model}, in which the sampler is replaced by a constant decision delay and the resulting switching conditions are solved exactly, gives that trend (Section~\ref{sec:cdm}). An \emph{approximation}, the harmonic balance of that model, reduces it to closed-form estimates suited to early design (Section~\ref{sec:hb}). Finally, \emph{numerical} experiments on the exact sampled loop measure how far the model and the approximation are from the truth, and show behaviour that neither predicts (Section~\ref{sec:experiments}). The grouping also explains the order of the paper: the exact results come first because they are the reference against which everything after them is judged.

\begin{itemize}
\item \emph{Exact.} Theorem~\ref{thm:nonexistence} and Remark~\ref{rem:limit}; Propositions~\ref{prop:orbits}--\ref{prop:xdc}; Corollary~\ref{cor:D}; Table~\ref{tab:freq}.
\item \emph{Model.} The switching conditions \eqref{eq:switch}.
\item \emph{Approximate.} The harmonic-balance conditions \eqref{eq:phase_cond}--\eqref{eq:bias_cond}; Corollary~\ref{cor:offset}.
\item \emph{Numerical.} Experiments A--F.
\end{itemize}

\section{Problem Setup}
\label{sec:setup}

\subsection{Loop Definition}

The sliding variable is the state error
\begin{equation}
s = x - x_{ref}, \qquad x_{ref} \ \text{constant},
\label{eq:s_def}
\end{equation}
and the control is the ideal relay
\begin{equation}
U = -M\,\sgn(s), \qquad M > 0 .
\label{eq:relay}
\end{equation}
The relay output drives the plant through an actuator. Both are first order, and $l$ denotes the Laplace variable to avoid confusion with the sliding variable $s$:
\begin{equation}
G_a(l) = \frac{k_a}{1+\tau_a l}, \qquad
G_p(l) = \frac{k_p}{1+\tau_p l}.
\label{eq:GaGp}
\end{equation}
The series transfer function from relay output $U$ to state $x$ is
\begin{equation}
G(l) \triangleq G_a(l)\,G_p(l) = \frac{k_a k_p}{(1+\tau_a l)(1+\tau_p l)},
\label{eq:G}
\end{equation}
with static gain
\begin{equation}
K \triangleq G(0) = k_a k_p .
\label{eq:K}
\end{equation}
We write $u_a$ for the actuator output, so that in the time domain
\begin{align}
\tau_a \dot u_a + u_a &= k_a U, \label{eq:act_ode}\\
\tau_p \dot x + x &= k_p u_a. \label{eq:plant_ode}
\end{align}

\begin{assumption}
\label{as:signs}
$M>0$, $k_a>0$, $k_p>0$, $\tau_a>0$, $\tau_p>0$, and $|x_{ref}|<KM$.
\end{assumption}

The case of interest is $x_{ref}\neq0$, which can make the switching asymmetric; $x_{ref}=0$ is included as the symmetric reference case. Under Assumption~\ref{as:signs} the sign in \eqref{eq:relay} gives negative feedback: when $s>0$ the state is above the reference, $U=-M$, and $x$ is driven down. The bound on $x_{ref}$ says that the reference lies inside the range the relay can hold through the static gain.

\subsection{Frequency and Magnitude Response}

For later use,
\begin{align}
|G(j\omega)| &= \frac{k_a k_p}{\sqrt{(1+\omega^2\tau_a^2)(1+\omega^2\tau_p^2)}}, \label{eq:Gmag}\\
\angle G(j\omega) &= -\arctan(\omega\tau_a) - \arctan(\omega\tau_p). \label{eq:Gphase}
\end{align}
The actuator gain $k_a$ scales the magnitude only. It does not enter the phase.

\subsection{What the Actuator Changes}

Without the actuator ($G_a = k_a$), the control $U$ appears in $\dot s$, the relative degree from $U$ to $s$ is one, and $s\equiv 0$ is reachable with infinitely fast switching. With the actuator, $\dot s$ depends on $u_a$ and not on $U$:
\begin{equation}
\dot s = \dot x = -\frac{x}{\tau_p} + \frac{k_p}{\tau_p}\,u_a ,
\label{eq:sdot}
\end{equation}
so the relative degree is two. After a switch, $u_a$ keeps its previous sign for a time of order $\tau_a$, the condition $s\dot s<0$ cannot hold pointwise, and $s$ overshoots zero. Eliminating $u_a$ from \eqref{eq:act_ode}--\eqref{eq:plant_ode} gives the second-order form
\begin{equation}
\tau_a\tau_p\,\ddot x + (\tau_a+\tau_p)\,\dot x + x = K\,U .
\label{eq:second}
\end{equation}
Section~\ref{sec:ct} shows that this overshoot is transient: the lag causes switching that speeds up without bound, and no steady oscillation. A steady chatter at a finite frequency needs one more ingredient. This paper takes it to be the sampling of a digital controller, introduced in Section~\ref{sec:sampled}.

\section{Continuous Time: No Periodic Orbit}
\label{sec:ct}

Solutions are understood in the sense of Filippov \cite{filippov1988}. The relay is read as the set-valued map $U\in-M\,\mathrm{SGN}(x-x_{ref})$, with $\mathrm{SGN}(0)=[-1,1]$, and a solution is an absolutely continuous function that satisfies \eqref{eq:act_ode}--\eqref{eq:plant_ode} almost everywhere with a measurable selection of $U$. Since $U$ is bounded, $u_a$ is absolutely continuous and $x$ is continuously differentiable. Since $\dot x=(k_pu_a-x)/\tau_p$ is itself absolutely continuous, $\ddot x$ exists almost everywhere.

\begin{theorem}[No periodic orbit in continuous time]
\label{thm:nonexistence}
Under Assumption~\ref{as:signs}, the loop \eqref{eq:relay}, \eqref{eq:act_ode}--\eqref{eq:plant_ode} has no nonconstant periodic solution.
\end{theorem}

\begin{proof}
Define the energy-like function
\begin{equation}
V \triangleq \tfrac12\,\tau_a\tau_p\,\dot x^2 + \tfrac12\,x^2 + KM\,|x-x_{ref}| .
\label{eq:V}
\end{equation}
Because $x$ and $\dot x$ are absolutely continuous, $V$ is absolutely continuous along solutions, and $V(t_2)-V(t_1)=\int_{t_1}^{t_2}\dot V\,dt$. Wherever $x\neq x_{ref}$, using \eqref{eq:second} with $U=-M\,\sgn(x-x_{ref})$,
\begin{align}
\dot V &= \dot x\,\big(\tau_a\tau_p\,\ddot x + x + KM\,\sgn(x-x_{ref})\big) \nonumber\\
&= -(\tau_a+\tau_p)\,\dot x^2 \le 0 .
\label{eq:Vdot}
\end{align}
Thus $V$ decreases whenever $\dot x\neq0$ and is constant only when $\dot x=0$. If $x=x_{ref}$ on a set $E$ of positive measure, then, since an absolutely continuous function has zero derivative almost everywhere on any of its level sets, $\dot x=0$ and $\tfrac{d}{dt}|x-x_{ref}|=0$ almost everywhere on $E$; every term of $\dot V$ then vanishes there, and \eqref{eq:Vdot} still holds without evaluating $\sgn(x-x_{ref})$ on the switching surface. Hence \eqref{eq:Vdot} holds for almost every $t$.

For a solution of period $T$, the state, and hence $V$, repeats after one period: $V(t_0+T)=V(t_0)$ for every $t_0$. Integrating \eqref{eq:Vdot} over one period therefore gives
\begin{equation*}
0 = V(t_0+T)-V(t_0) = -(\tau_a+\tau_p)\int_{t_0}^{t_0+T}\dot x^2\,dt .
\end{equation*}
Since $\tau_a+\tau_p>0$, $\dot x=0$ almost everywhere, and because $\dot x$ is continuous, $\dot x\equiv0$. Hence $x$ is constant (and so is $V$).
\end{proof}

\begin{remark}[Scope of the proof]
The argument uses neither a sinusoidal approximation nor symmetry. It covers biased references, every harmonic, and orbits with any number of switches per period.
\end{remark}

\begin{remark}[Where the state goes]
\label{rem:limit}
$V$ is nonincreasing and radially unbounded in $(x,\dot x)$, so every solution is bounded. A constant solution $x\equiv c\neq x_{ref}$ would need $c=-KM\,\sgn(c-x_{ref})$: for $c>x_{ref}$ this gives $c=-KM<x_{ref}$, and for $c<x_{ref}$ it gives $c=KM>x_{ref}$, both excluded by Assumption~\ref{as:signs}. The only constant solution, and so by Theorem~\ref{thm:nonexistence} the only periodic solution, is therefore the Filippov equilibrium $x=x_{ref}$, with $u_a\equiv x_{ref}/k_p$. On it the inclusion requires $x_{ref}\in-KM\,\mathrm{SGN}(0)=[-KM,KM]$, and by Assumption~\ref{as:signs} the equivalent control $U_{eq}=x_{ref}/K$ lies in the interior $(-M,M)$. An invariance argument for nonsmooth systems \cite{shevitz1994} then gives $x\to x_{ref}$. The switching that accompanies this convergence becomes arbitrarily fast, consistent with the fast switches described for relay feedback of pole excess two in \cite{johansson1999}. Section~\ref{sec:exp_ct} shows an example.
\end{remark}

\begin{remark}[Harmonic-balance image]
\label{rem:hbimage}
The first-harmonic phase condition for \eqref{eq:G} is $\angle G(j\wc)=-\pi$ (Section~\ref{sec:hb} with zero delay). By \eqref{eq:Gphase}, $-\angle G(j\omega) = \arctan(\omega\tau_a)+\arctan(\omega\tau_p)$. Each term lies in $(0,\pi/2)$ for finite $\omega>0$, so the sum is strictly less than $\pi$ and tends to $\pi$ only as $\omega\to\infty$. Harmonic balance therefore returns $\wc\to\infty$ and, by \eqref{eq:amp_cond} and \eqref{eq:rolloff}, $A\to0$, for any $k_a$, $k_p$ and $x_{ref}$. This is the formal frequency-domain counterpart of Theorem~\ref{thm:nonexistence}. It is not a proof of it, because harmonic balance is an approximate method. A finite chatter frequency therefore requires an element not present in \eqref{eq:G} \cite{tsypkin1984,young1999,boiko2005tac}; Remark~\ref{rem:breaks} lists the common ones.
\end{remark}

\begin{remark}[What breaks Theorem~\ref{thm:nonexistence}]
\label{rem:breaks}
The proof uses the fact that the relay force at time $t$ is the slope of the potential $KM|x-x_{ref}|$ at the current state, so the relay does no net work over a cycle and the damping in \eqref{eq:Vdot} removes energy. Steady chattering needs an element that lets the relay do positive net work. Three are common. \emph{Sampling or delay}: the switch lags the zero crossing, so the relay keeps pushing in the old direction after each crossing; this is the case analysed in Sections~\ref{sec:sampled}--\ref{sec:experiments}. \emph{Relay hysteresis}: the relay switches at $s=\pm h$ instead of $s=0$, so its output depends on the past and is no longer the slope of a potential. \emph{A third lag}, such as sensor dynamics, a faster actuator mode or a filter placed in the loop: \eqref{eq:second} becomes third order, the cancellation in \eqref{eq:Vdot} fails, and the phase of the linear part reaches $-180^\circ$ at a finite frequency. In each case the effective switch comes after the zero crossing. Hysteresis and additional lags are not analysed here.
\end{remark}

\begin{remark}[Implication for mitigation]
\label{rem:mitigation}
By Theorem~\ref{thm:nonexistence}, the continuous-time loop of this paper cannot sustain chattering: its switching dies out as the state converges to $x_{ref}$. Steady chattering in an implementation must therefore come from an element outside this model. In this paper it is the sampling of a digital controller, whose delay between a zero crossing and the switch that answers it injects energy that the damping must remove. Remedies that shorten this delay, such as a faster sample rate, act on the cause. A filter placed in the loop to suppress chattering adds a lag, which by Remark~\ref{rem:breaks} can itself sustain an oscillation, so it should be checked against the loop with the filter included.
\end{remark}

\section{Sampled Relay: Exact Periodic Orbits}
\label{sec:sampled}

\subsection{The Sampled Loop}

Let the controller evaluate the relay every $T_s$ seconds and hold the result:
\begin{equation}
\begin{aligned}
U(t) &= U_k \triangleq -M\,\sgn\big(x(kT_s)-x_{ref}\big),\\
& kT_s \le t < (k+1)T_s .
\end{aligned}
\label{eq:relay_sampled}
\end{equation}
At equality the relay is taken to return $+M$: $U_k=-M$ if $x(kT_s)>x_{ref}$ and $U_k=+M$ otherwise, and $\sgn$ in \eqref{eq:relay_sampled} and \eqref{eq:orbit_test} is read with this convention. The choice matters only when a sample falls exactly on the switching surface.

Between samples the loop is linear with constant input. With $z\triangleq(u_a,x)^\top$, \eqref{eq:act_ode}--\eqref{eq:plant_ode} read $\dot z = A_c z + B_c U$, where the subscript $c$ denotes continuous time. Integrating over one sample period with $U$ held constant gives the exact discrete-time (zero-order-hold) form, with subscript $d$,
\begin{equation}
\begin{aligned}
z_{k+1} &= A_d z_k + B_d U_k ,\\
A_d &= e^{A_c T_s}, \qquad B_d = \int_0^{T_s} e^{A_c\tau}B_c\,d\tau .
\end{aligned}
\label{eq:map}
\end{equation}
The eigenvalues of $A_d$ are $e^{-T_s/\tau_a}$ and $e^{-T_s/\tau_p}$, both inside the unit circle.

The chatter period $T_c$ and the sample time $T_s$ are distinct quantities. A periodic steady state repeats after $N$ samples. Let $N_+$ be the number of samples per period with $U_k=+M$. Then
\begin{equation}
T_c = N\,T_s, \qquad \wc = \frac{2\pi}{N\,T_s}, \qquad D = \frac{N_+}{N},
\label{eq:N}
\end{equation}
where $D$ is the duty cycle, the fraction of the period for which $U=+M$. $N$ may be odd and the two dwell times may differ.

\subsection{Orbit Test}

\begin{proposition}[Exact sampled orbits]
\label{prop:orbits}
Let $(u_0,\dots,u_{N-1})\in\{+M,-M\}^N$ be a switching pattern. The map \eqref{eq:map} driven by this pattern, repeated, has the unique $N$-periodic solution
\begin{equation}
z_0 = \big(I-A_d^N\big)^{-1}\sum_{j=0}^{N-1} A_d^{\,N-1-j}B_d\,u_j ,
\label{eq:z0}
\end{equation}
with $z_1,\dots,z_{N-1}$ following from \eqref{eq:map}. It is a periodic orbit of the closed loop \eqref{eq:relay_sampled}--\eqref{eq:map} if and only if
\begin{equation}
u_k = -M\,\sgn(x_k-x_{ref}), \qquad k=0,\dots,N-1 .
\label{eq:orbit_test}
\end{equation}
If, in addition, $x_k\neq x_{ref}$ for every $k$, the orbit is locally exponentially stable.
\end{proposition}

\begin{proof}
Iterating \eqref{eq:map} over one period and imposing $z_N=z_0$ gives \eqref{eq:z0}; the inverse exists because $A_d^N$ has spectral radius below one. Condition \eqref{eq:orbit_test} states that the relay reproduces the assumed pattern. If no sample lies on the switching surface, a small enough perturbation $\delta z_0$ leaves every sign in \eqref{eq:orbit_test} unchanged, so $\delta z_{k+N}=A_d^N\,\delta z_k$, which contracts.
\end{proof}

\begin{remark}[Coexisting orbits]
\label{rem:coexist}
The periodic solution \eqref{eq:z0} does not depend on $x_{ref}$, and \eqref{eq:orbit_test} is a set of $N$ inequalities, linear in $x_{ref}$. Each pattern is therefore an orbit for an interval of references, possibly empty, and the intervals of different patterns can overlap. Each pattern whose samples all avoid the switching threshold is then a locally stable orbit with its own basin, and the chatter frequency of the sampled loop depends on the initial state.
\end{remark}

\begin{remark}[Rational duty cycle]
Switching occurs only at sample instants, so $D=N_+/N$ is rational on every periodic orbit.
\end{remark}

\begin{remark}[Scaling with the relay gain]
\label{rem:scaling}
If $z_k$ solves \eqref{eq:relay_sampled}--\eqref{eq:map} for $(M,x_{ref})$ from the initial state $z_0$, then $c\,z_k$ solves it for $(cM,c\,x_{ref})$ from $c\,z_0$, $c>0$, with the same switching pattern. The set of orbits, their periods and their duty cycles therefore depend on $M$ and $x_{ref}$ only through $x_{ref}/M$, and every signal amplitude is proportional to $M$. For $x_{ref}=0$ the set of possible chatter periods does not depend on $M$ at all. Which of several coexisting orbits a particular run reaches is preserved only if the initial state is scaled as well.
\end{remark}

\subsection{Single-Pulse Patterns and Their Decision Delays}
\label{sec:delays}

A \emph{single-pulse} pattern has $N_+$ consecutive samples at $+M$ followed by $N-N_+$ at $-M$, with $1\le N_+\le N-1$. Its periodic solution can be written in continuous time. Let $T=NT_s$, $D=N_+/N$, and measure $t$ from the start of the $+M$ phase. For a unit-gain lag of time constant $\tau$ driven by the two-level wave of height $\pm1$, the periodic response is
\begin{equation}
y_\tau(t) =
\begin{cases}
1 - \dfrac{2(1-b)}{1-ab}\,e^{-t/\tau}, & 0\le t< DT,\\[9pt]
-1 + \dfrac{2(1-a)}{1-ab}\,e^{-(t-DT)/\tau}, & DT\le t<T,
\end{cases}
\label{eq:ytau}
\end{equation}
with $a=e^{-DT/\tau}$ and $b=e^{-(1-D)T/\tau}$. A partial-fraction expansion of \eqref{eq:G} then gives, for $\tau_a\neq\tau_p$ (see Remark~\ref{rem:confluent} for $\tau_a=\tau_p$),
\begin{equation}
x(t;T,D) = KM\,\frac{\tau_a\,y_{\tau_a}(t)-\tau_p\,y_{\tau_p}(t)}{\tau_a-\tau_p}.
\label{eq:xper}
\end{equation}
At the sample instants \eqref{eq:xper} coincides with the solution of Proposition~\ref{prop:orbits}.

\begin{remark}[Equal time constants]
\label{rem:confluent}
For $\tau_a=\tau_p=\tau$, the quotient in \eqref{eq:xper} is a difference quotient of $f(\sigma)\triangleq\sigma\,y_\sigma(t)$, and the limit $\tau_a\to\tau_p$ gives
\begin{equation}
\begin{aligned}
x(t;T,D) &= KM\,\frac{\partial}{\partial\sigma}\big(\sigma\,y_\sigma(t)\big)\Big|_{\sigma=\tau}\\
&= KM\big(y_\tau(t)+\tau\,\partial_\tau y_\tau(t)\big),
\end{aligned}
\label{eq:xper_confluent}
\end{equation}
so \eqref{eq:xper} extends continuously to $\tau_a=\tau_p$. On each phase $x-KU$ is then of the form $(c_1+c_2t)\,e^{-t/\tau}$. The exact map \eqref{eq:map} and Proposition~\ref{prop:orbits} need no such case distinction, because $A_d=e^{A_cT_s}$ is defined for any $\tau_a,\tau_p$; Experiment~F, which has $\tau_a=\tau_p$, uses only them.
\end{remark}

\begin{lemma}
\label{lem:unimodal}
The periodic response \eqref{eq:xper} has exactly one maximum and one minimum per period.
\end{lemma}

\begin{proof}
On a periodic solution $|x(t)|<KM$, because the impulse response of \eqref{eq:G} is positive with integral $K$ and $U$ is not identically $+M$ or $-M$. Take the two phases as the half-open intervals $[0,DT)$ and $[DT,T)$. On each, $U$ is constant and $x-KU$ is a combination of $e^{-t/\tau_a}$ and $e^{-t/\tau_p}$, or of $e^{-t/\tau}$ and $t\,e^{-t/\tau}$ when $\tau_a=\tau_p=\tau$. This combination is not identically zero, since $x\neq KU$, so $\dot x$ has at most one zero on each phase and at most two per period, a zero at a switching instant being counted once. Since $x$ is continuously differentiable, periodic and nonconstant, its maximum and minimum are two distinct zeros of $\dot x$. They are therefore the only zeros, and $x$ has exactly one maximum and one minimum per period.
\end{proof}

For $\min x<x_{ref}<\max x$ the sliding variable therefore crosses zero exactly twice per period: upward at $t^\uparrow$ and downward at $t^\downarrow$. The relay answers the upward crossing by switching to $-M$ at $t=DT$ and the downward crossing by switching to $+M$ at $t=T$. Define the crossing instants on one period as $t^\uparrow\in[0,T)$ and $t^\downarrow\in(0,T]$, with $t^\downarrow=T$ identified with $t=0$ by periodicity, and define the two \emph{decision delays} directly as
\begin{equation}
\tdu \triangleq DT - t^\uparrow, \qquad \tdd \triangleq T - t^\downarrow .
\label{eq:delays}
\end{equation}
By Lemma~\ref{lem:unimodal}, $\dot x$ vanishes only at the maximum and the minimum, so both crossings are transversal.

\begin{proposition}[Decision-delay test]
\label{prop:delays}
A single-pulse pattern $(N,N_+)$ is a periodic orbit of the sampled loop if and only if $\min x<x_{ref}<\max x$ and
\begin{equation}
0<\tdu\le T_s, \qquad 0\le\tdd<T_s .
\label{eq:delay_test}
\end{equation}
\end{proposition}

\begin{proof}
By Lemma~\ref{lem:unimodal}, $x>x_{ref}$ exactly on the interval $(t^\uparrow,t^\downarrow)$ of each period. Condition \eqref{eq:orbit_test} requires $x\le x_{ref}$ at the samples $t=0,\dots,(N_+-1)T_s$ and $x>x_{ref}$ at the samples $t=N_+T_s,\dots,(N-1)T_s$. This holds exactly when $(N_+-1)T_s\le t^\uparrow<N_+T_s$ and $(N-1)T_s<t^\downarrow\le NT_s$, which is \eqref{eq:delay_test}. If $x_{ref}$ lies outside $(\min x,\max x)$ all samples have the same sign and the pattern is not reproduced.
\end{proof}

\begin{remark}
Proposition~\ref{prop:delays} restates \eqref{eq:orbit_test} for single-pulse patterns: the relay acts at the first sample after each crossing, so each switch lags its crossing by less than one sample. The two delays are fixed by the pattern and the reference and generally differ. The asymmetry of the end points in \eqref{eq:delay_test} comes from the equality convention: $\tdd=0$ puts the downward crossing on the sample at $t=T$, equivalently $t=0$, which returns $+M$ as the pattern requires, whereas $\tdu=0$ would put the upward crossing on the sample at $t=DT$, which returns $+M$ instead of $-M$.
\end{remark}

\section{Relay Output and Mean State}
\label{sec:relay}

This section and the next describe a periodic steady state with period $T_c$ and chatter frequency
\begin{equation}
\wc = \frac{2\pi}{T_c},
\label{eq:Tc}
\end{equation}
however it arises. The phase is $\theta=\wc t$, and $D$ is the duty cycle, defined as the fraction of the period for which $U=+M$.

\subsection{Mean of the Relay Output}

$U$ takes the value $+M$ for a fraction $D$ of the period and $-M$ for the fraction $1-D$, so
\begin{align}
\udc &\triangleq \frac{1}{T_c}\int_0^{T_c} U(t)\,dt
= M D - M(1-D) \nonumber\\
&= M(2D-1).
\label{eq:Udc}
\end{align}
$\udc$ is the zero-frequency Fourier coefficient of $U$. Since $0<D<1$, it satisfies $|\udc|<M$.

\subsection{Mean State in Terms of the Duty Cycle}
\label{sec:xdc}

\begin{proposition}[Mean state]
\label{prop:xdc}
In any periodic steady state in which $U$ switches between $\pm M$ with duty cycle $D$,
\begin{equation}
\xdc = k_a k_p\,M\,(2D-1).
\label{eq:xdc}
\end{equation}
\end{proposition}

\begin{proof}
Denote the average over one period by $\langle\cdot\rangle \triangleq \frac{1}{T_c}\int_0^{T_c}(\cdot)\,dt$.

\emph{Step 1: relay.} From \eqref{eq:Udc}, $\langle U\rangle = M(2D-1)$.

\emph{Step 2: actuator.} Average \eqref{eq:act_ode} over one period:
\begin{equation}
\tau_a\langle \dot u_a\rangle + \langle u_a\rangle = k_a\langle U\rangle .
\end{equation}
Because $u_a$ is periodic,
\begin{equation}
\langle \dot u_a\rangle = \frac{u_a(T_c)-u_a(0)}{T_c} = 0,
\end{equation}
so
\begin{equation}
u_{a,DC} \triangleq \langle u_a\rangle = k_a\,M\,(2D-1).
\label{eq:uadc}
\end{equation}

\emph{Step 3: plant.} Average \eqref{eq:plant_ode} in the same way. Periodicity of $x$ gives $\langle\dot x\rangle = 0$, so
\begin{equation}
\xdc \triangleq \langle x\rangle = k_p\,u_{a,DC} = k_a k_p\,M\,(2D-1).
\end{equation}
\end{proof}

\begin{remark}
\label{rem:xdc_scope}
Proposition~\ref{prop:xdc} uses only periodicity and the two-level nature of $U$. It does not rely on a sinusoidal ansatz, on the number of pulses per period, or on whether the relay is sampled. The time constants $\tau_a,\tau_p$ do not appear: the mean passes through each block with its static gain, $\xdc = G(0)\,\udc$. The same argument applies to long-run averages of any bounded solution, with $D$ the long-run fraction of time at $+M$, because the averaged derivative terms vanish as the averaging window grows.
\end{remark}

\begin{corollary}[Duty cycle and mean sliding variable]
\label{cor:D}
Since $x_{ref}$ is constant, $\sdc = \xdc - x_{ref}$, and therefore
\begin{equation}
\sdc = K M (2D-1) - x_{ref},
\label{eq:sdc_D}
\end{equation}
\begin{equation}
D = \frac{1}{2} + \frac{x_{ref}+\sdc}{2KM}.
\label{eq:D_xref}
\end{equation}
Exact mean tracking, $\sdc=0$, would require the duty cycle
\begin{equation}
D^{\star} = \frac{1}{2} + \frac{x_{ref}}{2KM}.
\label{eq:Dstar}
\end{equation}
\end{corollary}

\begin{remark}[Equivalent control]
$\udc = M(2D-1)$ is the average control delivered by the relay. At $D=D^\star$ it equals $x_{ref}/K$, the equivalent control for the reference. The relay realises this value by pulse-width modulation.
\end{remark}

\begin{remark}[Existence]
\label{rem:exist}
A two-level steady state needs $0<D<1$, which by \eqref{eq:xdc} is $|\xdc|<KM$. For $D^\star$ this reads $|x_{ref}|<k_a k_p M$, which is the bound in Assumption~\ref{as:signs}.
\end{remark}

\begin{remark}[Mean error on a sampled orbit]
\label{rem:grid}
On a sampled periodic orbit \eqref{eq:sdc_D} becomes $\sdc = KM(2N_+/N-1)-x_{ref}$. The mean error takes values on a grid fixed by the pattern. A sampled orbit can have $D=\tfrac12$ although $x_{ref}\neq0$; the reference is then untracked in the mean, $\sdc=-x_{ref}$ (Section~\ref{sec:exp_coarse}).
\end{remark}

\subsection{Harmonics of a Single-Pulse Relay Output}

\begin{assumption}[Single pulse]
\label{as:single}
$U$ switches exactly twice per period.
\end{assumption}

Place the phase origin so that the interval on which $U=-M$ is centred on $\theta=\pi/2$. This interval lasts a fraction $1-D$ of the period, so in phase it has length $2\pi(1-D)$ and runs from $\tfrac{\pi}{2}-\pi(1-D)$ to $\tfrac{\pi}{2}+\pi(1-D)$. Writing these ends with
\begin{equation}
\gamma \triangleq \pi\left(\tfrac12 - D\right),
\label{eq:gamma}
\end{equation}
$U=-M$ on
\begin{equation}
\theta \in (-\gamma,\ \pi+\gamma),
\label{eq:pos_interval}
\end{equation}
an interval of length $\pi + 2\gamma$, and $U=+M$ on the remaining interval $(\pi+\gamma,\ 2\pi-\gamma)$, of length $\pi-2\gamma$. Definition \eqref{eq:gamma} gives the identities
\begin{equation}
\cos\gamma = \sin(\pi D), \qquad \sin\gamma = \cos(\pi D).
\label{eq:gammaD}
\end{equation}
The symmetric case corresponds to $D = \tfrac12$, $\gamma=0$.

The interval \eqref{eq:pos_interval} is centred on $\theta=\pi/2$, so $U$ is even in $\varphi \triangleq \theta-\pi/2$: it equals $-M$ for $|\varphi|<\alpha$ and $+M$ for $\alpha<|\varphi|\le\pi$, with half-width
\begin{equation}
\alpha \triangleq \frac{\pi}{2}+\gamma = \pi(1-D).
\label{eq:alpha}
\end{equation}
Its cosine coefficients are
\begin{align}
a_n &= \frac{2}{\pi}\left[-M\!\int_0^{\alpha}\!\cos n\varphi\,d\varphi + M\!\int_{\alpha}^{\pi}\!\cos n\varphi\,d\varphi\right] \nonumber\\
&= -\frac{4M}{n\pi}\sin(n\alpha), \qquad n\ge 1,
\label{eq:an}
\end{align}
and the sine coefficients vanish. Hence
\begin{equation}
U(\theta) = \udc - \frac{4M}{\pi}\sum_{n=1}^{\infty}\frac{\sin(n\alpha)}{n}\cos\!\Big(n\big(\theta-\tfrac{\pi}{2}\big)\Big).
\label{eq:U_series}
\end{equation}
The amplitude of the $n$-th harmonic is
\begin{equation}
|U_n| = \frac{4M}{n\pi}\,\big|\sin(n\pi D)\big| =
\begin{cases}
\dfrac{4M}{n\pi}\,|\cos(n\gamma)|, & n \text{ odd},\\[8pt]
\dfrac{4M}{n\pi}\,|\sin(n\gamma)|, & n \text{ even}.
\end{cases}
\label{eq:Un}
\end{equation}

\begin{remark}[Even harmonics]
\label{rem:even}
For $D=\tfrac12$ the even harmonics vanish and \eqref{eq:U_series} reduces to the square wave with amplitudes $4M/(n\pi)$, $n$ odd. For $D\neq\tfrac12$ even harmonics are present at every point of the loop. By Proposition~\ref{prop:xdc}, $D\neq\tfrac12$ exactly when $\xdc\neq0$: a nonzero reference produces even harmonics when the loop tracks it in the mean, and does not when the orbit has $D=\tfrac12$ (Remark~\ref{rem:grid}). Individual lines also vanish whenever $nD$ is an integer.
\end{remark}

For $n=1$, \eqref{eq:U_series} gives the fundamental
\begin{equation}
U_1(\theta) = -\frac{4M}{\pi}\sin(\pi D)\,\sin\theta .
\label{eq:U1}
\end{equation}

\section{Frequency Content Around the Loop}
\label{sec:freqmap}

\subsection{Propagation Through the Linear Blocks}

$G_a$ and $G_p$ are linear and time invariant. Each harmonic of \eqref{eq:U_series} passes through them independently, scaled in amplitude and shifted in phase, and no new frequency is created. The relay is the only element that generates frequencies. In steady state every signal in the loop therefore contains lines only in the set
\begin{equation}
\Omega = \{0\} \cup \{\,n\wc : n = 1,2,3,\dots\},
\label{eq:Omega}
\end{equation}
and the locations differ only in the amplitude attached to each line.

Writing $x = \xdc + x_{AC}$, where $x_{AC}$ is the zero-mean oscillatory part,
\begin{multline}
x_{AC}(t) = -\frac{4M}{\pi}\sum_{n=1}^{\infty}\frac{\sin(n\alpha)}{n}\,|G(jn\wc)|\\
\times\cos\!\Big(n\big(\wc t-\tfrac{\pi}{2}\big)+\angle G(jn\wc)\Big).
\label{eq:xac}
\end{multline}
The reference is constant, so $s_{AC}=x_{AC}$ and
\begin{equation}
s(t) = \underbrace{K M (2D-1) - x_{ref}}_{\sdc} \;+\; x_{AC}(t).
\label{eq:s_full}
\end{equation}
Equation \eqref{eq:s_full} with \eqref{eq:xac} is the frequency content of the sliding variable.

\begin{remark}[Exactness]
\label{rem:exact}
Under Assumption~\ref{as:single}, \eqref{eq:U_series}--\eqref{eq:s_full} and Table~\ref{tab:freq} are exact for the continuous-time signals, given $N$ and $N_+$ (or $\wc$ and $D$). The sampled relay output is still a two-level wave of height $\pm M$, so no hold magnitude factor enters: sampling affects the spectrum only through the instants at which $U$ switches. With $P>1$ pulses per period the same construction applies pulse by pulse. Lines then appear at multiples of the fundamental $2\pi/(NT_s)$, which lies below the mean pulse rate $2\pi P/(NT_s)$, and their amplitudes depend on the positions and widths of the individual pulses, not on $N$ and $N_+$ alone.
\end{remark}

\subsection{Harmonic Roll-Off}

For $n\wc \gg 1/\tau_a,\,1/\tau_p$,
\begin{equation}
|G_a(jn\wc)| \approx \frac{k_a}{n\wc\tau_a}, \qquad
|G(jn\wc)| \approx \frac{k_a k_p}{n^2\wc^2\tau_a\tau_p}.
\label{eq:rolloff}
\end{equation}
Combined with the $1/n$ envelope of \eqref{eq:Un}, the $n$-th line is bounded by an envelope that decays as $1/n$ at the relay output, $1/n^2$ at the actuator output, and $1/n^3$ in $x$ and $s$. These are envelopes. The lines themselves carry the factor $|\sin(n\pi D)|$ and can vanish.

The envelope is not uniform in $D$. Relative to the fundamental, the $n$-th line of $s$ is
\begin{equation}
\rho_n \triangleq \frac{|s_n|}{|s_1|} = \frac{|\sin(n\pi D)|}{n\,\sin(\pi D)}\cdot\frac{|G(jn\wc)|}{|G(j\wc)|}.
\label{eq:rho}
\end{equation}
The first factor is at most one and tends to one as $D\to0$ or $D\to1$. The second exceeds $1/n^2$ and tends to $1/n^2$ for $\wc$ well above both corner frequencies. In that regime
\begin{equation}
\rho_2 \approx \frac{|\cos(\pi D)|}{4}, \qquad \rho_n \lesssim \frac{1}{n^2}, \qquad \rho_3\big|_{D=1/2} \approx \frac{1}{27}.
\label{eq:rho2}
\end{equation}
Here $\rho_n\lesssim1/n^2$ is the worst case over $D\in(0,1)$ at a fixed $n$, approached only as $D\to0$ or $D\to1$. For any fixed $D$, $|\sin(n\pi D)|\le1$ gives $\rho_n\lesssim1/(n^3\sin\pi D)$, so $\rho_n$ falls with the $1/n^3$ envelope of Table~\ref{tab:freq}; the constant $1/\sin\pi D$ grows near extreme duty cycles, where the $1/n^2$ bound applies up to $n\approx1/\min(D,1-D)$.

\subsection{Frequency Map}

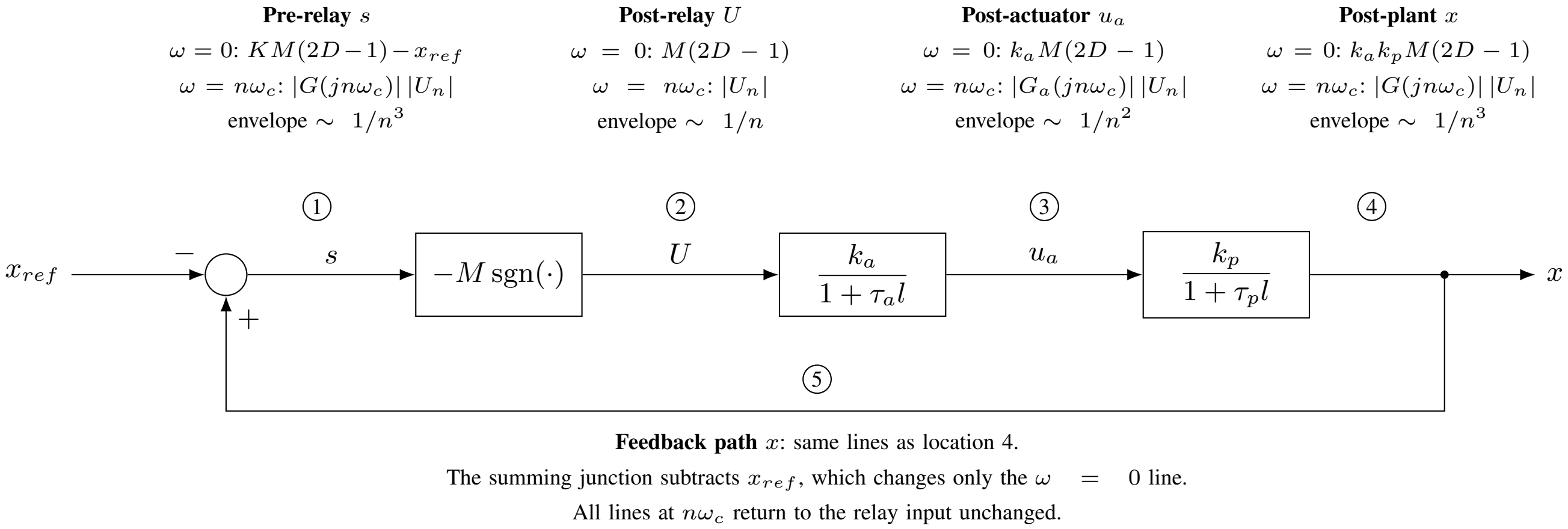
\begin{figure*}[!t]
\centering
\begin{tikzpicture}[>=Latex, font=\small,
  block/.style={draw, minimum height=2.6em, minimum width=5.2em},
  sum/.style={draw, circle, minimum size=1.3em, inner sep=0pt},
  tag/.style={draw, circle, inner sep=1pt, font=\scriptsize},
  note/.style={font=\scriptsize, align=center, text width=3.25cm}]

\node[sum] (sum) at (0,0) {};
\node[block] (relay) at (3.0,0) {$-M\,\sgn(\cdot)$};
\node[block] (act) at (7.0,0) {$\dfrac{k_a}{1+\tau_a l}$};
\node[block] (plant) at (11.0,0) {$\dfrac{k_p}{1+\tau_p l}$};
\coordinate (tap) at (13.4,0);
\coordinate (out) at (14.4,0);

\draw[->] (-1.7,0) node[left] {$x_{ref}$} -- node[pos=0.85, above] {$-$} (sum);
\draw[->] (sum) -- node[above, pos=0.5] {$s$} (relay);
\draw[->] (relay) -- node[above] {$U$} (act);
\draw[->] (act) -- node[above] {$u_a$} (plant);
\draw[->] (plant) -- (out) node[right] {$x$};
\fill (tap) circle (1.3pt);
\draw[->] (tap) -- (13.4,-1.5) -- (0,-1.5) -- node[pos=0.8, right] {$+$} (sum);

\node[tag] (t1) at (1.0,0.75) {1};
\node[tag] (t2) at (5.0,0.75) {2};
\node[tag] (t3) at (9.0,0.75) {3};
\node[tag] (t4) at (12.6,0.75) {4};
\node[tag] (t5) at (6.5,-1.15) {5};

\node[note] at (1.0,2.25) {\textbf{Pre-relay} $s$\\[3pt] $\omega=0$: $KM(2D-1)-x_{ref}$\\[3pt] $\omega=n\wc$: $|G(jn\wc)|\,|U_n|$\\[3pt] envelope $\sim 1/n^3$};
\node[note] at (5.0,2.25) {\textbf{Post-relay} $U$\\[3pt] $\omega=0$: $M(2D-1)$\\[3pt] $\omega=n\wc$: $|U_n|$\\[3pt] envelope $\sim 1/n$};
\node[note] at (9.0,2.25) {\textbf{Post-actuator} $u_a$\\[3pt] $\omega=0$: $k_aM(2D-1)$\\[3pt] $\omega=n\wc$: $|G_a(jn\wc)|\,|U_n|$\\[3pt] envelope $\sim 1/n^2$};
\node[note] at (12.9,2.25) {\textbf{Post-plant} $x$\\[3pt] $\omega=0$: $k_ak_pM(2D-1)$\\[3pt] $\omega=n\wc$: $|G(jn\wc)|\,|U_n|$\\[3pt] envelope $\sim 1/n^3$};
\node[note, text width=11cm] at (6.5,-2.25) {\textbf{Feedback path} $x$: same lines as location 4.\\[3pt] The summing junction subtracts $x_{ref}$, which changes only the $\omega=0$ line.\\[3pt] All lines at $n\wc$ return to the relay input unchanged.};
\end{tikzpicture}
\caption{Loop with the lines that can be present at each location in a single-pulse periodic steady state. Every location carries lines only in the set $\{0,\wc,2\wc,3\wc,\dots\}$; only the amplitudes differ. $|U_n|$ is given by \eqref{eq:Un}. Even $n$ are present only when $D\neq\tfrac12$. In the sampled loop the relay block is evaluated every $T_s$ and held.}
\label{fig:loop}
\end{figure*}

Fig.~\ref{fig:loop} marks five locations in the loop, and Table~\ref{tab:freq} lists the zero-frequency line and the amplitude of the possible line at $n\wc$ at each.

\begin{table*}[!t]
\caption{Frequency content at the five loop locations of Fig.~\ref{fig:loop} (single-pulse periodic steady state)}
\label{tab:freq}
\centering
\renewcommand{\arraystretch}{1.7}
\begin{tabular}{clllll}
\toprule
 & Location & Signal & Line at $\omega = 0$ & Amplitude of the line at $\omega = n\wc$, $n\ge1$ & Envelope \\
\midrule
1 & Pre-relay & $s$ & $k_a k_p M(2D-1) - x_{ref}$ & $\dfrac{4M}{n\pi}\,|\sin(n\pi D)|\,|G(jn\wc)|$ & $1/n^3$ \\
2 & Post-relay & $U$ & $M(2D-1)$ & $\dfrac{4M}{n\pi}\,|\sin(n\pi D)|$ & $1/n$ \\
3 & Post-actuator & $u_a$ & $k_a M(2D-1)$ & $\dfrac{4M}{n\pi}\,|\sin(n\pi D)|\,\dfrac{k_a}{\sqrt{1+n^2\wc^2\tau_a^2}}$ & $1/n^2$ \\
4 & Post-plant & $x$ & $k_a k_p M(2D-1)$ & $\dfrac{4M}{n\pi}\,|\sin(n\pi D)|\,|G(jn\wc)|$ & $1/n^3$ \\
5 & Feedback path & $x$ & $k_a k_p M(2D-1)$ & same as location 4 & $1/n^3$ \\
\bottomrule
\end{tabular}
\end{table*}

\section{Constant-Delay Model and Harmonic Balance}
\label{sec:model}

The forward map of Section~\ref{sec:freqmap} leaves $\wc$ and $D$ undetermined. Propositions~\ref{prop:orbits} and~\ref{prop:delays} test a given pattern but do not say which pattern to expect. This section gives two estimates. The first replaces the sampler by a constant delay and solves the resulting loop exactly. The second applies harmonic balance to that model and yields closed forms. Neither is exact for the sampled loop.

\subsection{Constant-Delay Model: Exact Switching Conditions}
\label{sec:cdm}

By Proposition~\ref{prop:delays}, on a single-pulse orbit each switch lags its crossing by a decision delay in $[0,T_s]$. Replace the two delays by one constant, $\tau_d\in(0,T_s]$, which gives the continuous-time loop
\begin{equation}
U(t) = -M\,\sgn\big(s(t-\tau_d)\big).
\label{eq:cdm}
\end{equation}
A single-pulse periodic solution of \eqref{eq:cdm} with period $T$ and duty cycle $D$ has the response \eqref{eq:xper}, and its two crossings occur $\tau_d$ before the two switches, $t^\uparrow=DT-\tau_d$ and $t^\downarrow=T-\tau_d$:
\begin{equation}
\begin{aligned}
x(DT-\tau_d;\,T,D) &= x_{ref}, \qquad \dot x(DT-\tau_d;\,T,D) > 0,\\
x(T-\tau_d;\,T,D) &= x_{ref}, \qquad \dot x(T-\tau_d;\,T,D) < 0 .
\end{aligned}
\label{eq:switch}
\end{equation}
The equalities are two equations for the two unknowns $T$ and $D$. The inequalities fix the direction of each crossing, so that the relay answers an upward crossing by switching to $-M$ and a downward crossing by switching to $+M$; without them a root of the equalities could place a falling crossing at $DT-\tau_d$. Requiring $\tau_d<\min(DT,(1-D)T)$ is not sufficient for this, because just after a switch the actuator lag keeps $x$ moving in its previous direction. The strict inequalities also exclude tangency. By Lemma~\ref{lem:unimodal} there are no other crossings, so a solution of \eqref{eq:switch} is a periodic solution of \eqref{eq:cdm}. Equation \eqref{eq:switch} is the time-domain condition of the exact relay methods \cite{tsypkin1984,boiko2009}, written for an asymmetric pulse. It involves no describing function and no assumption on the harmonics. The mean error then follows from \eqref{eq:sdc_D}.

\begin{remark}[Status of the model]
\label{rem:cdm_status}
Within the constant-delay loop \eqref{eq:cdm}, \eqref{eq:switch} is exact. As a description of the sampled loop it is a model, because the two decision delays of a sampled orbit are fixed by the orbit and are not equal. The natural single value is the mean of the admissible interval, $\tau_d=T_s/2$. The value $\tau_d=T_s$ is the longest delay Proposition~\ref{prop:delays} allows.
\end{remark}

\begin{remark}[Symmetric patterns]
\label{rem:sym}
For $x_{ref}=0$ and $D=\tfrac12$ the two delays coincide, $\tdu=\tdd=\tau_d(T)$, and intersecting the intervals in Proposition~\ref{prop:delays} gives an exact test in terms of one function: the symmetric pattern with $N$ even is an orbit if and only if $\tau_d(NT_s)<T_s$. The set of admissible $N$ is then read from the curve $\tau_d(T)$ (Section~\ref{sec:exp_sym}).
\end{remark}

\subsection{Harmonic Balance of the Constant-Delay Model}
\label{sec:hb}

Everything in this subsection is approximate. Approximate the sliding variable in \eqref{eq:cdm} by its mean and fundamental,
\begin{equation}
s(t) = \sdc + A\sin\big(\wc(t+\tau_d)\big), \qquad A>0 ,
\label{eq:ansatz}
\end{equation}
with the phase origin of Section~\ref{sec:relay}. Define
\begin{equation}
\beta \triangleq \frac{\sdc}{A}, \qquad |\beta|<1 .
\label{eq:beta}
\end{equation}
With $\theta=\wc t$, the delayed signal is $s(t-\tau_d)=\sdc+A\sin\theta$, which is positive exactly when $\sin\theta > -\beta$, which is the interval \eqref{eq:pos_interval} with $\gamma=\arcsin\beta$. With \eqref{eq:gamma},
\begin{equation}
D = \frac{1}{2} - \frac{\gamma}{\pi}
= \frac{1}{2} - \frac{1}{\pi}\arcsin\!\left(\frac{\sdc}{A}\right),
\label{eq:D}
\end{equation}
and substituting in \eqref{eq:Udc},
\begin{equation}
\udc = -\frac{2M}{\pi}\arcsin\!\left(\frac{\sdc}{A}\right).
\label{eq:Udc_gamma}
\end{equation}
Equations \eqref{eq:Udc_gamma} and \eqref{eq:U1} are the two gains of the two-input describing function of the ideal relay \cite{gelb1968}.

\begin{assumption}[Filter hypothesis]
\label{as:filter}
The harmonics of $s$ at $n\wc$, $n\ge 2$, are small enough that they do not move the zero crossings of $s$.
\end{assumption}

\begin{remark}
\label{rem:filter}
Under Assumption~\ref{as:filter} the relay input is treated as containing only the lines at $\omega=0$ and $\omega=\wc$. The lines at $n\wc$, $n\ge2$, are physically present at location 1 with the amplitudes of Table~\ref{tab:freq}; the assumption is that they are too small to shift the switching instants. Equation \eqref{eq:rho2} quantifies what is neglected. For a symmetric orbit the largest neglected line is about $1/27$ of the fundamental. For a biased orbit the second harmonic is about $|\cos(\pi D)|/4$ of the fundamental, which reaches $18\%$ at $D=0.75$, and it shifts the two crossings in opposite directions. The estimates below therefore degrade as $|D-\tfrac12|$ grows, while \eqref{eq:switch} does not.
\end{remark}

\subsubsection{Fundamental}

Passing \eqref{eq:U1} through $G$ gives the fundamental of $x$, which must equal the oscillatory part of \eqref{eq:ansatz}:
\begin{multline}
-\frac{4M}{\pi}\sin(\pi D)\,|G(j\wc)|\,\sin\!\big(\theta+\angle G(j\wc)\big)\\ = A\sin(\theta+\wc\tau_d) .
\label{eq:hb_fund}
\end{multline}
Matching phase and amplitude gives the \textbf{phase condition}
\begin{equation}
\arctan(\wc\tau_a)+\arctan(\wc\tau_p)+\wc\tau_d = \pi
\label{eq:phase_cond}
\end{equation}
and the \textbf{amplitude condition}
\begin{equation}
A = \frac{4M}{\pi}\,|G(j\wc)|\,\sin(\pi D).
\label{eq:amp_cond}
\end{equation}
Reading the phase condition as a total lag of $\pi$ (not $\pi+2\pi k$, $k\ge1$), the left side of \eqref{eq:phase_cond} is continuous and increases from $0$ without bound, so there is exactly one finite root for every $\tau_d>0$, and none for $\tau_d=0$ (Remark~\ref{rem:hbimage}).

\begin{remark}[Half-sample estimate]
\label{rem:half}
Taking $\tau_d=T_s/2$ is the same as approximating the hold by a delay of half a sample, $e^{-lT_s/2}$, and gives the estimate
\begin{equation}
\arctan(\wc\tau_a)+\arctan(\wc\tau_p)+\frac{\wc T_s}{2} = \pi .
\label{eq:phase_sampled}
\end{equation}
It is a phase-only estimate. Because the actual delays can lie anywhere in $[0,T_s]$, the model does not single out one frequency: it admits every $\wc\ge\omega_{min}$, where $\omega_{min}$ is the root of \eqref{eq:phase_cond} with $\tau_d=T_s$. This agrees in kind with the coexisting orbits of Remark~\ref{rem:coexist}. Equation \eqref{eq:phase_sampled} should be read as a representative value, not a prediction of the orbit, and $\omega_{min}$ as an estimate, not a bound: harmonic balance overestimates the frequency at a given delay, and Section~\ref{sec:exp_sym} has an orbit below $\omega_{min}$.
\end{remark}

\begin{remark}
\label{rem:indep}
In the model, \eqref{eq:phase_cond} involves only $\tau_a$, $\tau_p$ and $\tau_d$. It is independent of $M$, $k_a$, $k_p$, $x_{ref}$ and $D$. This independence is a property of the first-harmonic approximation. The exact conditions \eqref{eq:switch} couple $T$ and $D$, and Section~\ref{sec:exp_rest} shows that the pulse rate falls as $|x_{ref}|$ grows.
\end{remark}

\subsubsection{Mean}

From \eqref{eq:beta} and \eqref{eq:gammaD}, $\sdc = A\sin\gamma = A\cos(\pi D)$. With \eqref{eq:amp_cond},
\begin{equation}
\sdc = \frac{2M}{\pi}\,|G(j\wc)|\,\sin(2\pi D).
\label{eq:sdc_sin}
\end{equation}
Equating \eqref{eq:sdc_sin} with the exact relation \eqref{eq:sdc_D} gives the \textbf{bias condition}, a single scalar equation for the duty cycle:
\begin{equation}
k_a k_p M(2D-1) - \frac{2M}{\pi}\,|G(j\wc)|\,\sin(2\pi D) = x_{ref}.
\label{eq:bias_cond}
\end{equation}
The left side of \eqref{eq:bias_cond} is continuous in $D$ and runs from $-KM$ at $D=0$ to $KM$ at $D=1$, so a solution exists for every $|x_{ref}|<KM$. Its derivative with respect to $D$, $2KM-4M|G(j\wc)|\cos(2\pi D)$, is positive for every $D\in(0,1)$ whenever $|G(j\wc)|<k_ak_p/2$, and the solution is then unique. By \eqref{eq:Gmag} this holds whenever $\wc\max(\tau_a,\tau_p)>\sqrt3$. Without that condition the derivative can become negative near $D=0$ and $D=1$, where $\cos(2\pi D)\to1$, and \eqref{eq:bias_cond} can then have more than one solution at large $|x_{ref}|$. Near symmetric operation the derivative is positive unconditionally: at $D=\tfrac12$ it equals $2M(k_ak_p+2|G(j\wc)|)$. The branch of solutions through $D=\tfrac12$ at $x_{ref}=0$ is therefore locally unique for every $\wc>0$, and this is the branch linearised in Corollary~\ref{cor:offset}.

Equations \eqref{eq:phase_cond}, \eqref{eq:amp_cond} and \eqref{eq:bias_cond} determine $(\wc, A, D)$ once $\tau_d$ is chosen, and $\sdc$ then follows from \eqref{eq:sdc_sin}.

\subsubsection{Residual Mean Error}

\begin{corollary}[Mean tracking offset]
\label{cor:offset}
For small bias, write $D=\tfrac12-\delta$ with $|\delta|\ll1$ and linearise \eqref{eq:bias_cond} using $\sin(2\pi D)\approx 2\pi\delta$. Then
\begin{equation}
\sdc \approx \frac{-\,x_{ref}}{1+\dfrac{k_a k_p}{2\,|G(j\wc)|}} .
\label{eq:sdc_closed}
\end{equation}
\end{corollary}

\begin{proof}
Linearising, $-2KM\delta - 4M|G(j\wc)|\delta = x_{ref}$, so $\delta = -x_{ref}/\big(2M(K+2|G(j\wc)|)\big)$. From \eqref{eq:sdc_sin}, $\sdc\approx 4M|G(j\wc)|\,\delta$, which gives \eqref{eq:sdc_closed}.
\end{proof}

\begin{remark}[Equivalent gain]
\label{rem:keq}
Equation \eqref{eq:sdc_closed} is the two-input describing function result \cite{gelb1968,atherton1975,boiko2009} in this loop's parameters. For small bias, \eqref{eq:Udc_gamma} gives $\partial\udc/\partial\sdc=-2M/(\pi A)$: to slow signals the chattering relay acts as a proportional gain $k_{eq}=2M/(\pi A)$. With $A=4M|G(j\wc)|/\pi$ at $D=\tfrac12$, $k_{eq}=1/\big(2|G(j\wc)|\big)$, and the steady error of a proportional loop, $\sdc=-x_{ref}/(1+Kk_{eq})$, reproduces \eqref{eq:sdc_closed}. This gain is an approximation to the average behaviour. The exact sampled loop can have a different static response: on a single orbit the mean output is fixed by the pattern and does not move with the reference (Section~\ref{sec:exp_biased}). The gain should not be used directly to tune an outer loop or integral action without a check against the exact map \eqref{eq:map}.
\end{remark}

\begin{remark}[Sign and limits]
\label{rem:sign}
For $x_{ref}>0$ the offset \eqref{eq:sdc_closed} is negative: on average the state sits below the reference. The offset vanishes for $x_{ref}=0$ and in the limit $|G(j\wc)|\to0$, that is, as the chatter frequency grows. As $|G(j\wc)|$ increases the offset moves toward $-x_{ref}$. Since $|G(j\wc)|<k_ak_p$ for every $\wc>0$, \eqref{eq:sdc_closed} gives $|\sdc|<\tfrac23|x_{ref}|$.
\end{remark}

\begin{figure}[!t]
\centering
\includegraphics[width=\columnwidth]{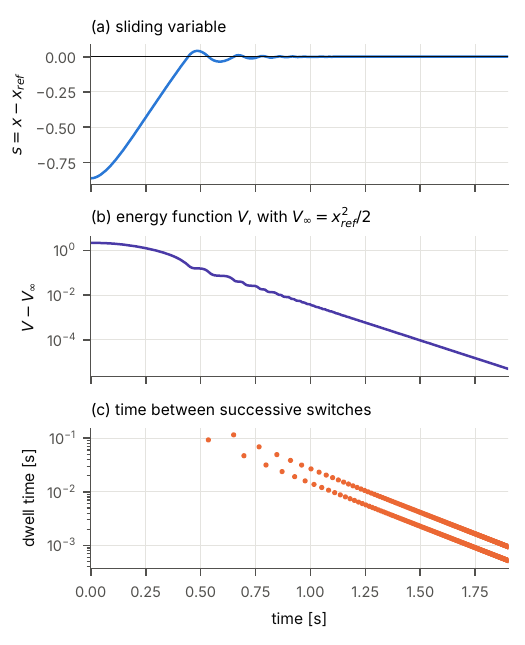}
\caption{Experiment A. Continuous-time loop without sampling, $x_{ref}=0.8632$, started from rest. (a) Sliding variable. (b) The function $V$ of \eqref{eq:V} above its limit. (c) Time between successive switches; the upper branch is the dwell at $+M$, the lower branch the dwell at $-M$.}
\label{fig:conttime}
\end{figure}

\begin{figure*}[!t]
\centering
\includegraphics[width=\textwidth]{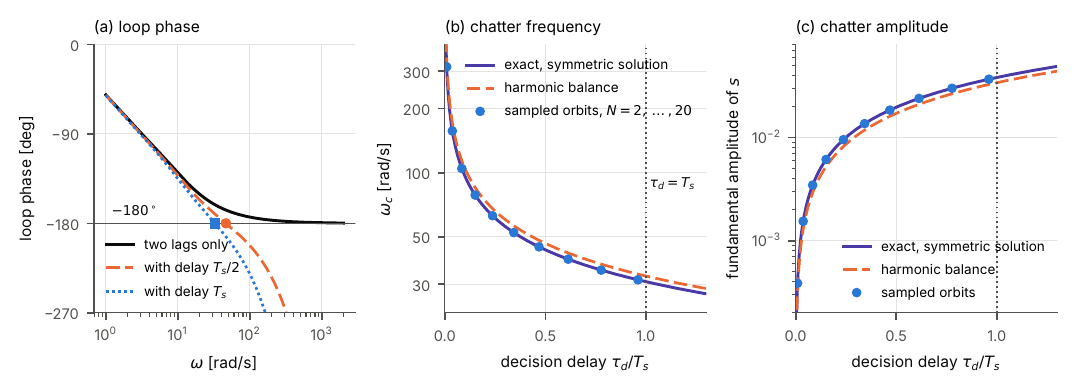}
\caption{Experiment B. (a) Loop phase with two lags only and with a delay of $T_s/2$ and $T_s$; markers are the roots of \eqref{eq:phase_cond}. (b) Chatter frequency against decision delay for the symmetric solution: exact relation from \eqref{eq:xper}, harmonic balance \eqref{eq:phase_cond}, and the ten sampled orbits of Table~\ref{tab:sym}. Orbits exist only to the left of $\tau_d=T_s$. (c) Fundamental amplitude of $s$ for the same three.}
\label{fig:delay}
\end{figure*}

\section{Numerical Experiments}
\label{sec:experiments}

\subsection{Setup}

All sampled-loop numbers in this section come from the exact map \eqref{eq:map} and from Proposition~\ref{prop:orbits}; no numerical integrator is involved. The parameters are
\begin{equation}
\begin{gathered}
k_a=2, \quad k_p=1.5, \quad M=1,\\
\tau_a=0.1~\text{s}, \quad \tau_p=1~\text{s}, \quad T_s=0.01~\text{s},
\end{gathered}
\label{eq:params}
\end{equation}
so that $K=3$. The half-sample estimate \eqref{eq:phase_sampled} gives $\wc=46.58$~rad/s ($N=13.5$), and \eqref{eq:phase_cond} with $\tau_d=T_s$ gives $\omega_{min}=32.72$~rad/s ($N=19.2$).

The relay follows the equality convention stated after \eqref{eq:relay_sampled}. A steady state is identified from the relay sequence: after $4\times10^5$ samples for runs started from rest, or $3\times10^4$ samples for runs from random initial states, the period is the smallest $N\le4000$ (respectively $N\le2000$) for which $U_{k+N}=U_k$ over the last $12\,000$ (respectively $6000$) samples. Line amplitudes on an orbit are Fourier coefficients of the exact trajectory, integrated in closed form over each sample interval. The switching conditions \eqref{eq:switch} are solved by a Newton-type root finder and were checked against a direct simulation of \eqref{eq:cdm}, with which they agree to $0.05\%$ in frequency.

\subsection{Experiment A: Continuous-Time Loop}
\label{sec:exp_ct}

Fig.~\ref{fig:conttime} shows the continuous-time loop \eqref{eq:relay}, with no sampling and no delay, started from rest with $x_{ref}=0.8632$. The trajectory is computed switch by switch from the closed-form solution between switches. The sliding variable overshoots once and then converges to zero while the relay switches faster and faster: 400 switches occur in the first $1.92$~s, and the time between switches falls from $0.093$~s to $4.9\times10^{-4}$~s. The two branches in panel (c) are the dwell times at $+M$ and at $-M$, whose ratio tends to $D^\star/(1-D^\star)$. The function $V$ of \eqref{eq:V} decreases monotonically to $V_\infty=x_{ref}^2/2$, its value at the Filippov equilibrium. There is no steady oscillation, as Theorem~\ref{thm:nonexistence} and Remark~\ref{rem:limit} state.

\begin{figure}[!t]
\centering
\includegraphics[width=0.96\columnwidth]{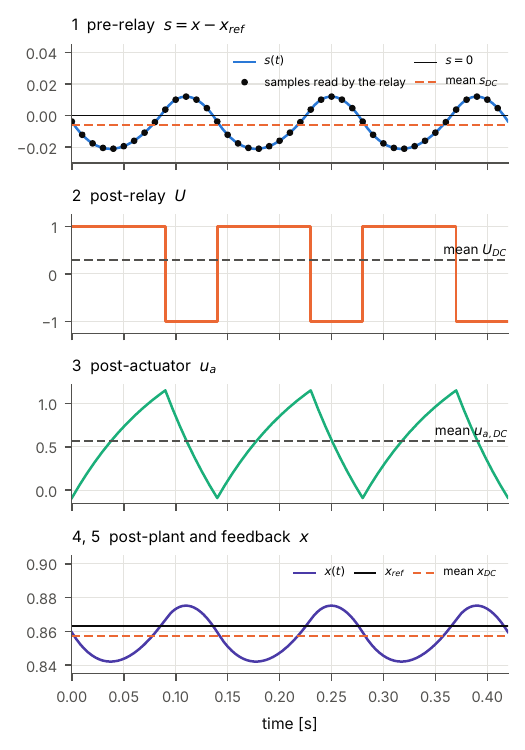}
\caption{Experiment C. Three periods of the exact sampled orbit $(N,N_+)=(14,9)$ for $x_{ref}=0.8632$. Dots in the top panel are the samples read by the relay. Dashed lines are mean values.}
\label{fig:traces}
\end{figure}

\begin{figure*}[!t]
\centering
\includegraphics[width=\textwidth]{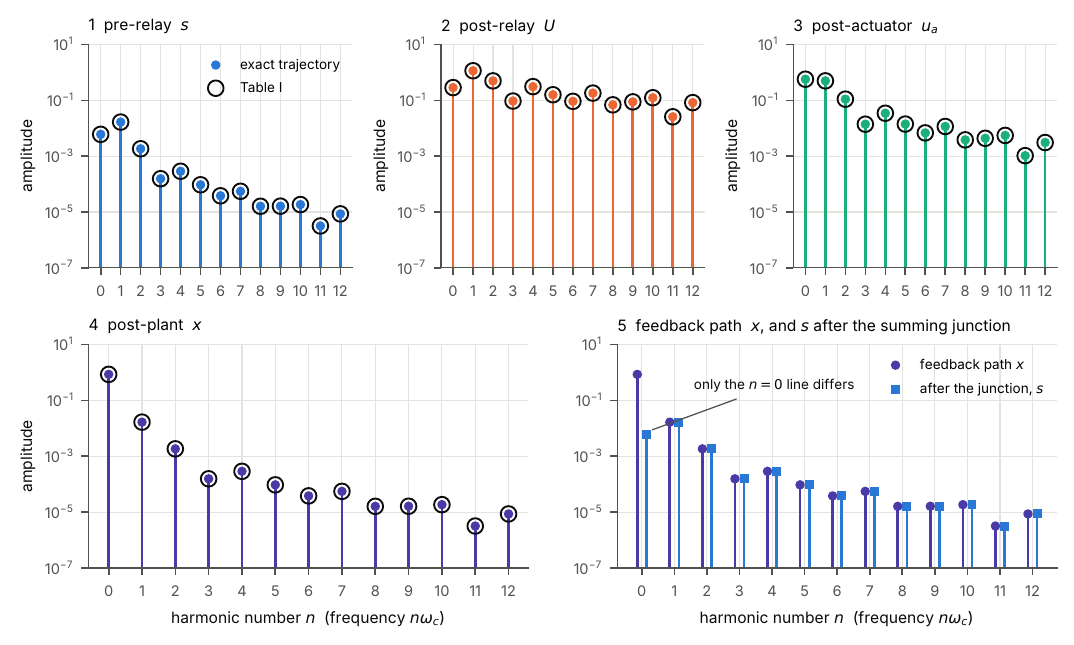}
\caption{Experiment C. Line amplitudes at the five loop locations on the orbit $(14,9)$. Filled marks with stems: Fourier coefficients of the exact trajectory. Open circles: Table~\ref{tab:freq} with $D=N_+/N$ and $\wc=2\pi/(NT_s)$. Panel 5 compares the feedback path $x$ (circles) with the sliding variable $s$ after the summing junction (squares).}
\label{fig:spectra}
\end{figure*}

\subsection{Experiment B: Coexisting Symmetric Orbits}
\label{sec:exp_sym}

Take $x_{ref}=0$. Testing \eqref{eq:orbit_test} for the patterns with $N/2$ samples at $+M$ followed by $N/2$ at $-M$ shows that a symmetric orbit exists for every even $N$ from 2 to 20 and for no larger $N$. Ten orbits coexist, each with every sample off the threshold and therefore locally exponentially stable, with frequencies from $31.4$ to $314.2$~rad/s (Table~\ref{tab:sym}).

Remark~\ref{rem:sym} explains the count. Fig.~\ref{fig:delay}(b) plots the exact relation between the decision delay and the frequency of the symmetric solution, obtained from \eqref{eq:xper}. The delay grows monotonically with the period and reaches $T_s$ at $30.79$~rad/s ($N=20.4$), so exactly the even $N\le20$ are admissible: $N=20$ has $\tau_d=0.961\,T_s$ and $N=22$ would need $1.162\,T_s$. The ten orbits lie on the exact curve. The harmonic-balance phase condition \eqref{eq:phase_cond} lies above it: at a given frequency it overestimates the delay by $13$ to $21\%$, and at a given delay it overestimates the frequency, by $7\%$ at $\tau_d=T_s/2$ ($46.58$ against $43.45$~rad/s). This is why $\omega_{min}=32.72$~rad/s is not a bound: the orbit $N=20$ at $31.42$~rad/s lies below it, while the exact limit $30.79$~rad/s is respected. Panel (a) shows the phase curves behind \eqref{eq:phase_cond}: with two lags only the phase never reaches $-180^\circ$ (Remark~\ref{rem:hbimage}), and the delay bends it through $-180^\circ$ at a finite frequency. Panel (c) shows the fundamental amplitude of $s$, which falls toward zero with the delay, in line with Theorem~\ref{thm:nonexistence}.

Started from rest, the loop settles on $N=12$, $\wc=52.36$~rad/s; the half-sample estimate is $11\%$ low. The first sample of this run lies on the switching surface, so the run depends on the equality convention; the same orbit is reached if the relay returns $-M$ at equality. From 200 random initial states, drawn independently and uniformly from $|u_a|\le k_aM$, $|x|\le KM$ (NumPy default generator, seed 1), the loop reached the symmetric orbits with the frequencies of Table~\ref{tab:sym}, most often $N=16$. The other 51 runs reached two distinct 42-sample orbits (27 and 24 runs), mirror images of each other under sign reversal. Each has three unequal pulses, $D=\tfrac12$ and every sample off the threshold, with fundamental $14.96$~rad/s and mean pulse rate $44.88$~rad/s. The orbits with $N<12$ exist but were not reached.

\begin{table}[!t]
\caption{Experiment B: the ten symmetric orbits for $x_{ref}=0$}
\label{tab:sym}
\centering
\setlength{\tabcolsep}{4.5pt}
\begin{tabular}{cccccc}
\toprule
 & $\wc$ & \multicolumn{2}{c}{$\tau_d/T_s$} & Margin & Runs \\
\cmidrule(lr){3-4}
$N$ & [rad/s] & exact & \eqref{eq:phase_cond} & $[\times10^{-3}]$ & of 200 \\
\midrule
2 & 314.16 & 0.009 & 0.011 & 0.014 & 0 \\
4 & 157.08 & 0.037 & 0.045 & 0.110 & 0 \\
6 & 104.72 & 0.084 & 0.100 & 0.368 & 0 \\
8 & 78.54 & 0.151 & 0.177 & 0.866 & 0 \\
10 & 62.83 & 0.237 & 0.277 & 1.676 & 0 \\
12 & 52.36 & 0.343 & 0.397 & 2.866 & 2 \\
14 & 44.88 & 0.468 & 0.538 & 4.494 & 36 \\
16 & 39.27 & 0.613 & 0.700 & 3.812 & 73 \\
18 & 34.91 & 0.777 & 0.881 & 2.462 & 37 \\
20 & 31.42 & 0.961 & 1.082 & 0.482 & 1 \\
\bottomrule
\multicolumn{6}{l}{\footnotesize Margin: smallest $|x_k-x_{ref}|$ over the samples of the orbit.}\\
\multicolumn{6}{l}{\footnotesize The remaining 51 runs reached three-pulse orbits with $N=42$.}
\end{tabular}
\end{table}

\begin{figure}[!t]
\centering
\includegraphics[width=\columnwidth]{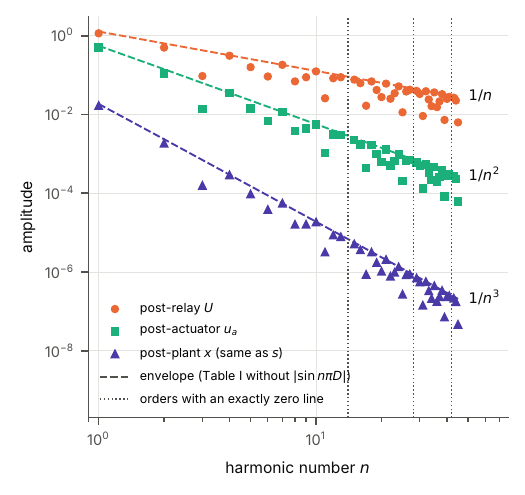}
\caption{Experiment C. Line amplitudes on the orbit $(14,9)$ at three locations (markers) and their envelopes (dashed lines of the same colour). Dotted verticals mark the orders $n=14,28,42$, where $nD$ is an integer and the line is exactly zero.}
\label{fig:rolloff}
\end{figure}

\begin{figure}[!t]
\centering
\includegraphics[width=\columnwidth]{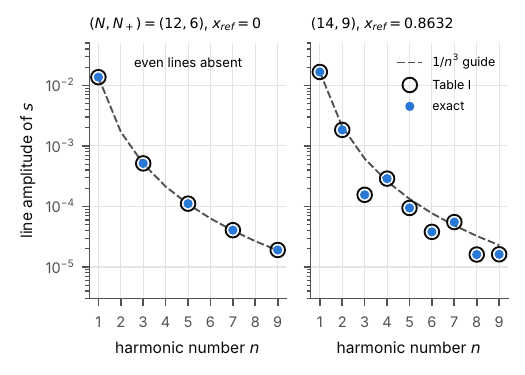}
\caption{Experiment C. Lines of the sliding variable on two exact sampled orbits: the symmetric orbit reached from rest for $x_{ref}=0$ (left) and the biased single-pulse orbit (right). Filled marks: exact trajectory. Open circles: Table~\ref{tab:freq}. Dashed: $1/n^3$ guide through the fundamental.}
\label{fig:even}
\end{figure}

\begin{figure*}[!t]
\centering
\includegraphics[width=\textwidth]{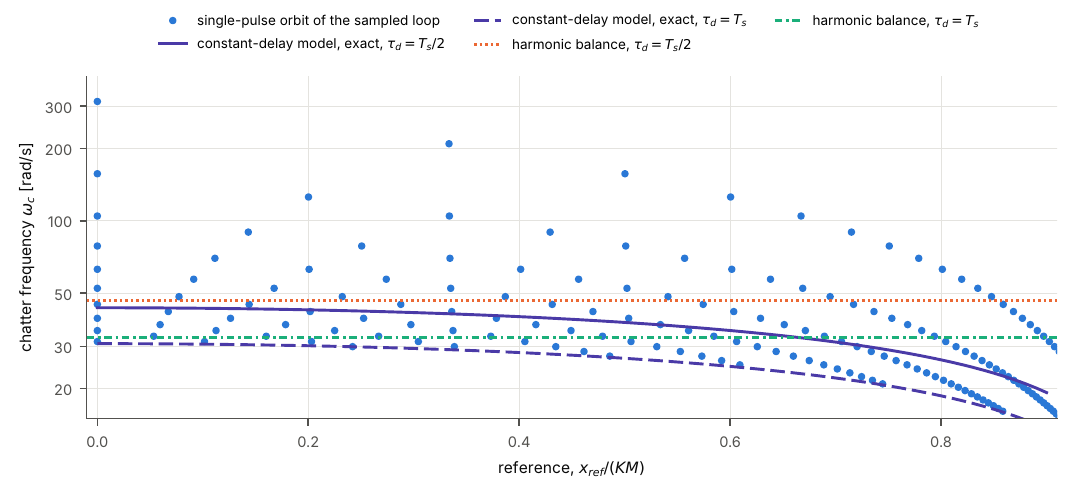}
\caption{Experiment D. Single-pulse orbits of the sampled loop with $N\le80$. Each marker is one pattern $(N,N_+)$, placed at the midpoint of the reference interval on which it is an orbit (width at most $0.003\,KM$) and at its frequency $2\pi/(NT_s)$. Curves: exact solution \eqref{eq:switch} of the constant-delay model for two delays. Horizontal lines: harmonic balance \eqref{eq:phase_cond} for the same delays.}
\label{fig:orbitmap}
\end{figure*}

\subsection{Experiment C: A Biased Single-Pulse Orbit}
\label{sec:exp_biased}

For a pattern with one pulse per period, \eqref{eq:orbit_test} holds only for $x_{ref}$ in a narrow interval. For $(N,N_+)=(14,9)$, $D=0.643$, the interval is $0.8594<x_{ref}<0.8670$. Take its midpoint, $x_{ref}=0.8632$ ($x_{ref}/KM=0.288$). The loop reaches this orbit from rest, at $\wc=44.88$~rad/s. Its decision delays are $\tdu=0.456\,T_s$ and $\tdd=0.406\,T_s$, both inside the limits of Proposition~\ref{prop:delays}.

\subsubsection{Waveforms}
Fig.~\ref{fig:traces} shows three periods of the orbit at the loop locations. The relay output is a two-level wave that spends nine samples at $+M$ and five at $-M$. The actuator turns it into exponential segments, and the plant smooths these into a nearly sinusoidal $x$. The sliding variable is the same waveform shifted down by $x_{ref}$, and each switch follows the first sample after a zero crossing. Its mean is below zero, so the state sits slightly under the reference on average.

\subsubsection{Mean values}
With $D=9/14$, Proposition~\ref{prop:xdc} and Corollary~\ref{cor:D} give $\udc=0.285714$, $u_{a,DC}=0.571429$, $\xdc=0.857143$ and $\sdc=-6.057\times10^{-3}$. The means of the exact trajectory agree to all digits shown. Throughout the interval of references the switching sequence and the duty cycle are the same, so the mean output stays at $\xdc=0.8571$. On this orbit the local slope of mean output against reference is zero, and the mean error changes one-for-one with the reference. The static response of the sampled loop is a staircase, and the equivalent gain of Remark~\ref{rem:keq} describes its average, not the response on one orbit.

\subsubsection{Frequency content at the five locations}
Fig.~\ref{fig:spectra} shows the lines of the exact trajectory at each location of Fig.~\ref{fig:loop}, with the entries of Table~\ref{tab:freq} overlaid. Every location carries lines at $0,\wc,2\wc,\dots$ only. The amplitudes agree with Table~\ref{tab:freq} to a relative difference below $10^{-9}$ for $n\le12$, which is the accuracy of the computation. Panel 5 shows the feedback path and the signal after the summing junction side by side: they differ only at $\omega=0$, where the junction has removed $x_{ref}$ and the line drops from $0.8571$ in $x$ to $0.0061$ in $s$.

\subsubsection{Roll-off and vanishing lines}
Fig.~\ref{fig:rolloff} plots the lines up to $n=45$ with the envelopes of Section~\ref{sec:freqmap}. Every line lies on or below its envelope, and the envelopes fall as $1/n$, $1/n^2$ and $1/n^3$ after the relay, actuator and plant. Because $D=9/14$, the lines at $n=14$, $28$ and $42$ vanish exactly, which is why \eqref{eq:rolloff} describes envelopes and not the lines themselves.

\subsubsection{Even harmonics}
Fig.~\ref{fig:even} compares the lines of $s$ on the symmetric orbit reached from rest for $x_{ref}=0$ with those on the biased orbit. On the symmetric orbit only odd lines are present; the even coefficients of the exact trajectory are below $10^{-17}$. On the biased orbit every order is present, as Remark~\ref{rem:even} states. The second harmonic of $s$ is $0.110$ of the fundamental, against $|\cos(\pi D)|/4=0.108$ from \eqref{eq:rho2}. On the symmetric orbit the third harmonic is $0.038$ of the fundamental, against $1/27=0.037$.

\subsubsection{Estimates}
With $\tau_d=T_s/2$, the constant-delay conditions \eqref{eq:switch} give $\wc=41.65$~rad/s, $D=0.6427$ and $\sdc=-7.24\times10^{-3}$. Harmonic balance gives $\wc=46.58$~rad/s from \eqref{eq:phase_sampled}, $D=0.6427$ from \eqref{eq:bias_cond}, $\sdc=-6.72\times10^{-3}$ from \eqref{eq:sdc_sin} and $-7.71\times10^{-3}$ from \eqref{eq:sdc_closed}. Against the orbit ($44.88$~rad/s, $D=0.6429$, $\sdc=-6.06\times10^{-3}$) all three duty cycles are accurate, the two frequencies bracket the true one within $8\%$, and the offsets are $11$ to $27\%$ too large.

\begin{figure*}[!t]
\centering
\includegraphics[width=\textwidth]{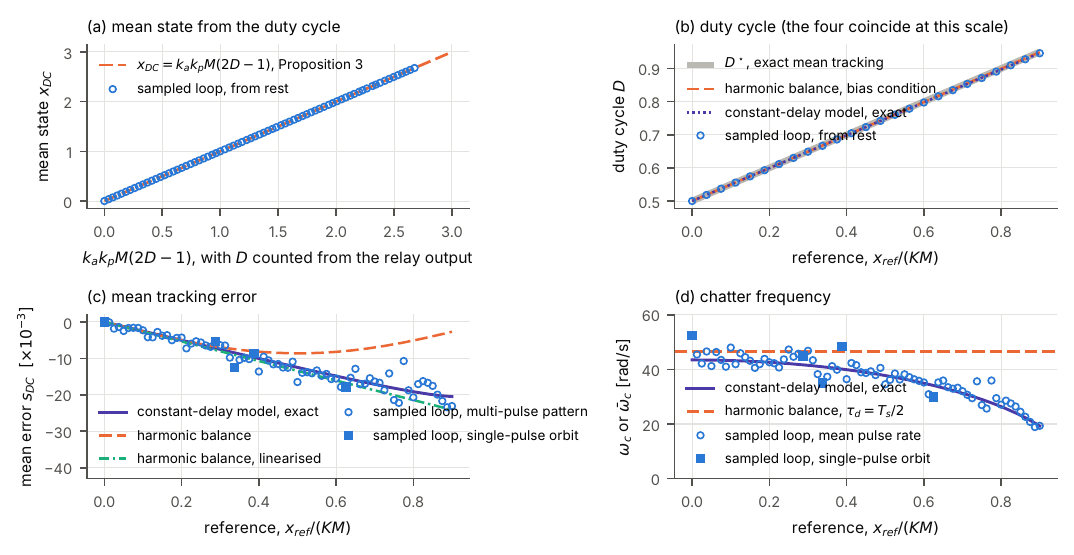}
\caption{Experiment E. Sampled loop started from rest for 73 references. (a) Mean state against \eqref{eq:xdc}. (b) Duty cycle; the four series coincide at this scale and are drawn with different line types, every third run shown. (c) Mean error against the constant-delay solution \eqref{eq:switch} with $\tau_d=T_s/2$, harmonic balance \eqref{eq:sdc_sin} and its linearisation \eqref{eq:sdc_closed}. (d) Mean pulse rate against the same model and \eqref{eq:phase_sampled}. Filled squares are runs that reached a single-pulse orbit.}
\label{fig:sweep}
\end{figure*}

\begin{table*}[!t]
\caption{Experiment E: sampled loop \eqref{eq:params} started from rest, with the constant-delay and harmonic-balance estimates for $\tau_d=T_s/2$}
\label{tab:rest}
\centering
\begin{tabular}{ccccccccccccc}
\toprule
 & \multicolumn{6}{c}{Exact simulation} & \multicolumn{3}{c}{Constant-delay model \eqref{eq:switch}} & \multicolumn{3}{c}{Harmonic balance at \eqref{eq:phase_sampled}} \\
\cmidrule(lr){2-7}\cmidrule(lr){8-10}\cmidrule(lr){11-13}
$x_{ref}/KM$ & $N$ & $N_+$ & $P$ & $\bar\omega_c$ & $D$ & $\sdc\!\times\!10^3$ & $\wc$ & $D$ & $\sdc\!\times\!10^3$ & $D$ \eqref{eq:bias_cond} & $\sdc\!\times\!10^3$ \eqref{eq:sdc_sin} & $\sdc\!\times\!10^3$ \eqref{eq:sdc_closed} \\
\midrule
0.05 & 122 & 64 & 8 & 41.20 & 0.5246 & $-2.46$ & 43.40 & 0.5248 & $-1.26$ & 0.5248 & $-1.33$ & $-1.34$ \\
0.10 & 131 & 72 & 10 & 47.96 & 0.5496 & $-2.29$ & 43.24 & 0.5496 & $-2.52$ & 0.5496 & $-2.64$ & $-2.68$ \\
0.20 & 841 & 504 & 57 & 42.59 & 0.5993 & $-4.28$ & 42.59 & 0.5992 & $-5.04$ & 0.5992 & $-5.02$ & $-5.36$ \\
1/3 & 230 & 153 & 15 & 40.98 & 0.6652 & $-8.70$ & 41.02 & 0.6653 & $-8.38$ & 0.6654 & $-7.42$ & $-8.93$ \\
0.50 & 91 & 68 & 5 & 34.52 & 0.7473 & $-16.48$ & 37.74 & 0.7479 & $-12.47$ & 0.7486 & $-8.60$ & $-13.39$ \\
0.60 & 232 & 185 & 13 & 35.21 & 0.7974 & $-15.52$ & 34.93 & 0.7975 & $-14.85$ & 0.7986 & $-8.20$ & $-16.07$ \\
0.80 & 116 & 104 & 5 & 27.08 & 0.8966 & $-20.69$ & 26.36 & 0.8968 & $-19.14$ & 0.8992 & $-5.09$ & $-21.43$ \\
\bottomrule
\multicolumn{13}{l}{\footnotesize Frequencies in rad/s. Harmonic balance gives $\wc=46.58$~rad/s for every reference.}
\end{tabular}
\end{table*}

\begin{figure*}[!t]
\centering
\includegraphics[width=\textwidth]{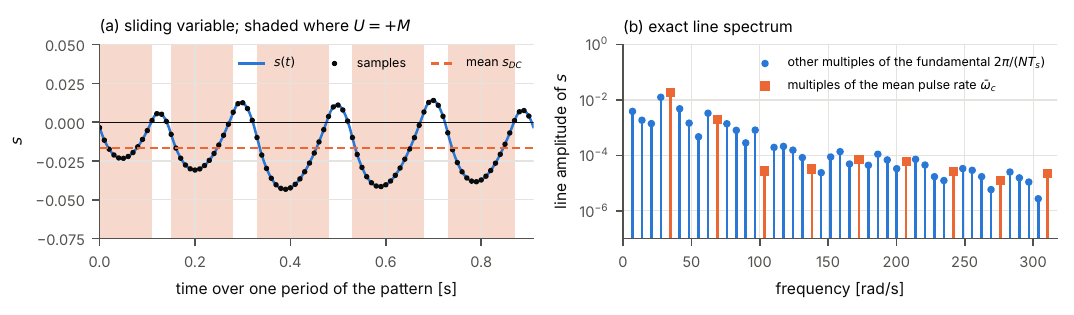}
\caption{Experiment E. Multi-pulse pattern reached from rest for $x_{ref}/KM=0.5$: $N=91$, $N_+=68$, $P=5$. (a) Sliding variable over one period of the pattern, with the samples read by the relay; shading marks $U=+M$. (b) Exact line spectrum of $s$. Squares are the multiples of the mean pulse rate; circles are the other multiples of the fundamental.}
\label{fig:sampled}
\end{figure*}

\subsection{Experiment D: Map of Single-Pulse Orbits}
\label{sec:exp_map}

By Remark~\ref{rem:coexist} each single-pulse pattern is an orbit for one interval of references, which follows from \eqref{eq:xper} at the sample instants. Fig.~\ref{fig:orbitmap} places every such orbit with $N\le80$ in the plane of reference and frequency. Three things stand out.

First, the intervals are narrow. The widest, for $(14,7)$, has width $0.009$ in $x_{ref}$, and together the single-pulse orbits with $N\le200$ cover $19\%$ of the range $0\le x_{ref}<KM$. For most references the loop has no single-pulse orbit at all.

Second, where single-pulse orbits exist they can coexist: ten at $x_{ref}=0$. Away from zero at most two were found at the same reference, for example $(9,5)$ and $(18,10)$, on less than $1\%$ of the range.

Third, the cloud has a lower edge, and the edge falls with the bias. Every orbit in the figure lies above the exact constant-delay curve for $\tau_d=T_s$, the longest delay Proposition~\ref{prop:delays} allows; the closest comes within $0.1\%$. This is an observation about the example, not a theorem. The two harmonic-balance values are horizontal lines, since \eqref{eq:phase_cond} does not involve the reference, and for $x_{ref}/KM>0.6$ orbits lie well below both.

\subsection{Experiment E: Generic Bias, Loop Started From Rest}
\label{sec:exp_rest}

The loop is started from rest for 73 references, $x_{ref}/KM=0,0.0125,\dots,0.9$. Five runs land on single-pulse orbits. The others settle on long periodic patterns, up to $N=841$, with $P$ pulses of unequal width per period: the pulse-width dither by which a sampled relay approximates a duty cycle it cannot realise with one short pattern. For these the mean pulse rate $\bar\omega_c\triangleq2\pi P/(NT_s)$ is not the fundamental of the pattern, and Table~\ref{tab:freq} does not apply. Fig.~\ref{fig:sweep} shows the results, and Table~\ref{tab:rest} lists seven of the references.

\emph{Mean state} (panel a). The identity $\xdc=KM(2D-1)$ holds in every run to $10^{-13}$, as Proposition~\ref{prop:xdc} requires.

\emph{Duty cycle} (panel b). The measured duty cycle is within $0.004$ of $D^\star$, within $0.004$ of the bias condition \eqref{eq:bias_cond} and within $0.002$ of the constant-delay solution. This is mostly the exact relation \eqref{eq:D_xref}: $D$ stays close to $D^\star$ because $\sdc$ is small.

\emph{Mean error} (panel c). The measured offsets scatter about the constant-delay solution, which is nearly linear in the reference. For $x_{ref}/KM\ge0.1$ their root-mean-square relative deviation from it is $17\%$. The harmonic-balance formula \eqref{eq:sdc_sin} follows the same curve up to $x_{ref}/KM\approx0.3$ and then bends back toward zero; at large bias it is low by a factor of up to nine. The linearised formula \eqref{eq:sdc_closed} stays within $11\%$ of the constant-delay solution up to $x_{ref}/KM=0.8$ and matches the measurements as well as it does. The reason is visible in the two derivations. The factor $\sin(2\pi D)$ in \eqref{eq:sdc_sin} comes from locating the crossings on the fundamental alone, which is poor once the second harmonic is large (Remark~\ref{rem:filter}), whereas \eqref{eq:switch} locates them on the full waveform. Formula \eqref{eq:sdc_closed} keeps only the slope at $D=\tfrac12$, where harmonic balance is accurate, and the exact solution happens to stay close to that slope.

\emph{Chatter frequency} (panel d). The mean pulse rate falls from $41$--$48$~rad/s at small bias to $27$~rad/s at $x_{ref}/KM=0.8$ and $19$~rad/s at $0.9$. Harmonic balance gives $46.58$~rad/s throughout. The constant-delay solution falls in the same way, from $43.4$ to $26.4$ and $19.3$~rad/s. Over the 72 nonzero references the root-mean-square relative deviation of the measured pulse rate is $8\%$ from the constant-delay solution and $26\%$ from \eqref{eq:phase_sampled}. The fall of the pulse rate with bias is therefore a property of the delayed relay loop that the first-harmonic phase condition cannot represent (Remark~\ref{rem:indep}).

Fig.~\ref{fig:sampled} shows one of these patterns, for $x_{ref}/KM=0.5$. The period is $N=91$ samples with $P=5$ pulses of 11 to 15 samples, so the fundamental is $6.90$~rad/s and the mean pulse rate is $34.52$~rad/s. The largest line of $s$ is at the pulse rate, but lines are present at every multiple of the fundamental, and the one just below the pulse rate has $66\%$ of its amplitude. A measured spectrum with lines below the pulse rate is the signature of a multi-pulse pattern.

\subsection{Experiment F: Coarse Sampling}
\label{sec:exp_coarse}

With $k_a=k_p=M=1$, $\tau_a=\tau_p=T_s=1$~s and $x_{ref}=0.05$, an enumeration of all patterns up to $N=12$ finds two orbits. On the first the relay alternates every sample ($N=2$, $\wc=\pi$~rad/s), with sampled $x=\pm0.0689$. On the second it alternates every two samples ($N=4$, $\wc=\pi/2$~rad/s); this is the one reached from rest. Equation \eqref{eq:phase_sampled} gives $1.92$~rad/s and matches neither. Both orbits have $D=\tfrac12$, so the reference is untracked in the mean, $\sdc=-0.05$, and there are no even harmonics although $x_{ref}\neq0$ (Remarks~\ref{rem:grid} and~\ref{rem:even}).

\begin{remark}[Scope of the delay model]
\label{rem:scope}
Equations \eqref{eq:cdm} and \eqref{eq:phase_cond} treat sampling as additional lag in a continuous-time loop. They do not model the inter-sample overshoot of a sampled relay, which produces chattering even for a relative-degree-one plant with no actuator \cite{furuta1990,gao1995}. The two mechanisms are distinct, and the delay model should not be used to predict the chatter period in a regime where inter-sample overshoot dominates, as the example above shows.
\end{remark}

\section{Conclusion}
\label{sec:conclusion}

For the loop studied, the results divide as follows.

\emph{Usable as stated.} The continuous-time loop does not chatter in steady state: its only periodic solution is the equilibrium $x\equiv x_{ref}$ (Theorem~\ref{thm:nonexistence}, Remark~\ref{rem:limit}). The mean state and mean error follow from the duty cycle alone, for any pattern (Proposition~\ref{prop:xdc}, Corollary~\ref{cor:D}). Given the period and duty cycle of a single-pulse orbit, Table~\ref{tab:freq} gives every line amplitude at every point of the loop exactly. Whether a given sampled pattern is an orbit, and its state, follow from Proposition~\ref{prop:orbits}; for a single-pulse pattern the test is that both decision delays are shorter than one sample (Proposition~\ref{prop:delays}). At a fixed ratio $x_{ref}/M$, ripple scales with the relay gain and the set of possible switching patterns does not change (Remark~\ref{rem:scaling}).

\emph{Usable as a model.} The constant-delay conditions \eqref{eq:switch} with $\tau_d=T_s/2$ give the trend of the pulse rate and of the mean error with the reference. In the main example the pulse rate reached from rest deviates from them by $8\%$ in the root mean square, and the mean error by $17\%$. With $\tau_d=T_s$ they gave a lower edge to every single-pulse orbit found.

\emph{Usable as estimates.} The half-sample phase condition \eqref{eq:phase_sampled} gives a representative chatter frequency near zero bias when $T_s$ is well below the time constants; it does not follow the fall of the pulse rate with bias. The duty cycle from \eqref{eq:bias_cond} is accurate. The linearised offset \eqref{eq:sdc_closed} gives the mean error to the accuracy of the model; \eqref{eq:sdc_sin} should not be used beyond $x_{ref}/KM\approx0.3$. In the coarse-sampling example the phase condition matches neither orbit.

\emph{Not predicted.} The sampled loop can have several stable orbits, and the analysis does not say which one is reached. For a generic nonzero reference the steady state has many unequal pulses per period.

For design, this means the following. The mean error follows from the duty cycle for any pattern, and the duty cycle is fixed almost entirely by the reference. For a single-pulse pattern, actuator rating and filter placement can be read from Table~\ref{tab:freq} once a period is assumed; for a multi-pulse pattern the spectrum must be computed from the exact map \eqref{eq:map}. The period is the uncertain input. A chatter frequency for a digital controller should therefore be specified as a band, established from the admissible patterns of Propositions~\ref{prop:orbits} and~\ref{prop:delays} or from measured spectra over the operating range, with \eqref{eq:switch} as a starting point, and the band should be allowed to move down with the operating point. The fundamental $2\pi/(NT_s)$ and the mean pulse rate $2\pi P/(NT_s)$ should be kept distinct when that band is stated. The equivalent gain of Remark~\ref{rem:keq} is an approximation, not a tuning rule.

Two sampling configurations were tested: the main example, with $T_s$ one tenth of the faster time constant, in detail, and a coarse case with $T_s$ equal to both time constants. The numerical statements above are observations about those examples, not bounds. The effect of a filter inserted in the loop on the admissible patterns, and nonlinear actuators and plants, are left for future work.

\section*{Acknowledgment}
The authors thank the late Prof.~Vadim Utkin of The Ohio State University for his guidance and for discussions on chattering in sliding mode control.

\section*{Declaration on Use of AI}
Generative AI tools (Claude, Anthropic) assisted with code development, figure scripting and language editing; all models, simulations, results and text were checked by the authors, who are responsible for them.



\begin{IEEEbiographynophoto}{Devesh Upadhyay}
(SM) received the Ph.D. degree in mechanical engineering from The Ohio State University, Columbus, OH, USA. He is currently the Chief Technology Officer at Saab Inc., Syracuse, NY, USA. His work has spanned nonlinear control theory, modeling and simulation, automotive emissions and powertrain control, artificial intelligence and applied machine learning, autonomy, and physical AI. He is a Senior Member of the IEEE.
\end{IEEEbiographynophoto}

\begin{IEEEbiographynophoto}{Bradley C. Glenn}
received the B.S., M.S., and Ph.D. degrees in mechanical engineering from The Ohio State University, Columbus, OH, USA, in 1997, 1999, and 2004, respectively.

He was previously with Battelle Memorial Institute, Columbus, OH, USA, and currently leads data science work in commercial banking at Huntington National Bank, Columbus, OH, USA. He holds 24 U.S. patents and has authored more than 12 peer-reviewed journal articles, including papers in \emph{Nature}, \emph{Scientific Reports}, \emph{IEEE/ASME Transactions on Mechatronics}, and \emph{IEEE Transactions on Control Systems Technology}. His work has spanned financial anomaly detection, demand-response and power systems, fuel cells and electrochemical systems, automotive control, closed-loop neural stimulation, and machine-learning-based sensing. His research interests include anomaly detection, model-predictive control, observer design, and optimization of complex systems.
\end{IEEEbiographynophoto}

\vfill

\end{document}